\documentclass[trackchanges, twocolumn]{aastex701}
\usepackage[utf8]{inputenc}

\usepackage{comment}
\usepackage{siunitx}
\DeclareSIUnit\parsec{pc}
\usepackage{xspace}
\newcommand{\lrdname}{U20698\xspace}
\usepackage{lipsum}
\usepackage{newunicodechar}
\newunicodechar{̭}{}

\begin{document}

   \title{Hot-dust obscuration after all: MIRI reveals the nature of the Little Red Dot A2744-20698 at Cosmic Noon} 

\author[orcid=0009-0001-8880-944X,sname=Catone,gname=Michele]{Michele Catone}
\affiliation{Dipartimento di Fisica e Astronomia "G. Galilei", Università di Padova, Vicolo dell’Osservatorio 3, 35122 Padova, Italy}
\affiliation{INAF -- Osservatorio Astronomico di Padova, Vicolo dell’Osservatorio 5, 35122, Padova, Italy}
\email[show]{michele.catone@phd.unipd.it}
\correspondingauthor{Michele Catone, Pierluigi Rinaldi}

\author[orcid=0000-0002-5104-8245,sname='Pierluigi Rinaldi']{Pierluigi Rinaldi}
\altaffiliation{Cosmic Frontier Center Prize Fellow}
\affiliation{Department of Astronomy, The University of Texas at Austin, Austin, TX 78712, USA}
\affiliation{Cosmic Frontier Center, The University of Texas at Austin, Austin, TX 78712, USA}
\email[show]{prinaldi@utexas.edu}

\author[orcid=0000-0001-8386-3546,sname='Edoardo Iani']{Edoardo Iani}
\email[]{} 
\affiliation{Institute of Science and Technology Austria (ISTA), Am Campus 1, 3400 Klosterneuburg, Austria}

\author[orcid=0000-0002-4985-3819,sname='Roberto Maiolino']{Roberto Maiolino}
\email[]{} 
\affiliation{Kavli Institute for Cosmology, University of Cambridge, Madingley Road, Cambridge, CB3 0HA, UK} 
\affiliation{Cavendish Laboratory - Astrophysics Group, University of Cambridge, 19 JJ Thomson Avenue, Cambridge, CB3 0HE, UK}
\affiliation{Department of Physics and Astronomy, University College London, Gower Street, London WC1E 6BT, UK}

\author[orcid=0000-0002-6336-3293,sname='Piero Madau']{Piero Madau}
\email[]{} 
\affiliation{Dipartimento di Fisica “G. Occhialini,” Università degli Studi di Milano-Bicocca, Piazza della Scienza 3, I-20126 Milano, Italy} 
\affiliation{Department of Astronomy \& Astrophysics, University of California, 1156 High Street, Santa Cruz, CA 95064, USA}

\author[orcid=0000-0002-6719-380X,sname='Stefano Carniani']{Stefano Carniani}
\email[]{} 
\affiliation{Scuola Normale Superiore, Piazza dei Cavalieri 7, I-56126 Pisa, Italy}

\author[orcid=0000-0001-7095-7543,sname='Giulia Rodighiero']{Giulia Rodighiero}
\email[]{} 
\affiliation{Dipartimento di Fisica e Astronomia "G. Galilei", Università di Padova, Vicolo dell’Osservatorio 3, 35122 Padova, Italy}
\affiliation{INAF -- Osservatorio Astronomico di Padova, Vicolo dell’Osservatorio 5, 35122, Padova, Italy}

\author[orcid=0000-0002-9627-5281,sname='Cristina Ramos-Almeida']{Cristina Ramos Almeida}
\email[]{} 
\affiliation{Instituto de Astrofísica de Canarias, Calle Vía Láctea, s/n, E-38205, La Laguna, Tenerife, Spain}
\affiliation{Departamento de Astrofísica, Universidad de La Laguna, E-38206, La Laguna, Tenerife, Spain}

\author[orcid=0000-0001-6278-032X, sname='Lukas J. Furtak']{Lukas J. Furtak}
\altaffiliation{Cosmic Frontier Center Prize Fellow}
\email[]{}
\affiliation{Department of Astronomy, The University of Texas at Austin, Austin, TX 78712, USA}
\affiliation{Cosmic Frontier Center, The University of Texas at Austin, Austin, TX 78712, USA}

\author[orcid=0000-0003-1282-7454, sname='Anthony J. Taylor']{Anthony J. Taylor}
\email[]{}
\affiliation{Department of Astronomy, The University of Texas at Austin, Austin, TX 78712, USA}
\affiliation{Cosmic Frontier Center, The University of Texas at Austin, Austin, TX 78712, USA}

\author[orcid=0000-0001-8519-1130, sname='Steven L. Finkelstein']{Steven L. Finkelstein}
\email[]{}
\affiliation{Department of Astronomy, The University of Texas at Austin, Austin, TX 78712, USA}
\affiliation{Cosmic Frontier Center, The University of Texas at Austin, Austin, TX 78712, USA}

\author[orcid=0000-0002-0302-2577, sname='John Chisholm']{John Chisholm}
\email[]{}
\affiliation{Department of Astronomy, The University of Texas at Austin, Austin, TX 78712, USA}
\affiliation{Cosmic Frontier Center, The University of Texas at Austin, Austin, TX 78712, USA}

\author[orcid=0000-0003-4528-5639,sname='Pablo G. Pérez-González']{Pablo G. Pérez-González}
\email[]{} 
\affiliation{Centro de Astrobiolog\'ia (CAB), CSIC–INTA, Cra. de Ajalvir Km.~4, 28850- Torrej\'on de Ardoz, Madrid, Spain}

\author[orcid=0000-0002-8909-8782, sname='Stacey Alberts']{Stacey Alberts}
\email[]{}
\affiliation{AURA for the European Space Agency (ESA), Space Telescope Science Institute, 3700 San Martin Dr., Baltimore, MD 21218, USA}

\author[orcid=0000-0002-7093-1877,sname='Javier \'Alvarez-M\'arquez']{Javier \'Alvarez-M\'arquez}
\email[]{} 
\affiliation{Centro de Astrobiolog\'ia (CAB), CSIC–INTA, Cra. de Ajalvir Km.~4, 28850- Torrej\'on de Ardoz, Madrid, Spain}

\author[orcid=0000-0001-6813-875X, sname='Guillermo Barro']{Guillermo Barro}
\email[]{}
\affiliation{University of the Pacific, Stockton, CA 90340, USA}

\author[orcid=0000-0001-8183-1460, sname='Karina I. Caputi']{Karina I. Caputi}
\email[]{}
\affiliation{Kapteyn Astronomical Institute, University of Groningen, P.O. Box 800, 9700AV Groningen, The Netherlands}

\author[orcid=0009-0001-9689-0436, sname='Saksham Chandna']{Saksham Chandna}
\email[]{}
\affiliation{Scuola Normale Superiore, Piazza dei Cavalieri 7, I-56126 Pisa, Italy}

\author[orcid=0000-0002-9090-4227, sname='Luis Colina']{Luis Colina}
\email[]{} 
\affiliation{Centro de Astrobiolog\'ia (CAB), CSIC–INTA, Cra. de Ajalvir Km.~4, 28850- Torrej\'on de Ardoz, Madrid, Spain}

\author[orcid=0000-0003-2119-277X, sname='Alejandro Crespo G\'omez']{Alejandro Crespo G\'omez}
\email[]{} 
\affiliation{Space Telescope Science Institute, 3700 San Martin Drive, Baltimore, Maryland 21218, USA}

\author[orcid=0000-0001-8706-2252, sname='Ivan Delvecchio']{Ivan Delvecchio}
\email[]{}
\affiliation{INAF – Osservatorio di Astrofisica e Scienza dello Spazio di Bologna, Via Gobetti 93/3, I-40129 Bologna, Italy}

\author[orcid=0000-0003-2388-8172,sname='Francesco D'Eugenio']{Francesco D'Eugenio}
\email[]{} 
\affiliation{Kavli Institute for Cosmology, University of Cambridge, Madingley Road, Cambridge, CB3 0HA, UK} 
\affiliation{Cavendish Laboratory - Astrophysics Group, University of Cambridge, 19 JJ Thomson Avenue, Cambridge, CB3 0HE, UK}

\author[orcid=0000-0002-7200-8293, sname='Simona Gallerani']{Simona Gallerani}
\email[]{}
\affiliation{Scuola Normale Superiore, Piazza dei Cavalieri 7, I-56126 Pisa, Italy}

\author[orcid=0000-0003-4565-8239,sname='Kevin Hainline']{Kevin Hainline}
\email[]{} 
\affiliation{Steward Observatory, University of Arizona, 933 North Cherry Avenue, Tucson, AZ 85721, USA}

\author[orcid=0000-0002-1660-9502,sname='Xihan Ji']{Xihan Ji}
\email[]{} 
\affiliation{Institute for Astronomy, School of Physics, Zhejiang University, 310058 Hangzhou, China}

\author[orcid=0009-0003-7423-8660, sname='Ignas Juod\v{z}balis']{Ignas Juod\v{z}balis}
\email[]{}
\affiliation{Max Planck Institute for Astrophysics, Karl-Schwarzschild-Str. 1, 85748 Garching, Germany}

\author[orcid=0000-0002-7612-0469, sname='Sarah Kendrew']{Sarah Kendrew}
\email[]{}
\affiliation{European Space Agency (ESA), Space Telescope Science Institute, 3700 San Martin Dr., Baltimore, MD 21218, USA}

\author[orcid=0000-0002-8360-3880, sname='Dale D. Kocevski']{Dale D. Kocevski}
\email[]{}
\affiliation{Department of Physics and Astronomy, Colby College, Waterville, ME 04901, USA}

\author[orcid=0000-0001-6251-649X, sname='Mingyu Li']{Mingyu Li}
\email[]{}
\affiliation{Department of Astronomy, Tsinghua University, Beijing 100084, China}
\affiliation{Kavli Institute for Cosmology, University of Cambridge, Madingley Road, Cambridge, CB3 0HA, UK}
\affiliation{Cavendish Laboratory - Astrophysics Group, University of Cambridge, 19 JJ Thomson Avenue, Cambridge, CB3 0HE, UK}

\author[orcid=0000-0002-8858-6784, sname='Federica Loiacono']{Federica Loiacono}
\email[]{}
\affiliation{INAF – Osservatorio di Astrofisica e Scienza dello Spazio di Bologna, Via Gobetti 93/3, I-40129 Bologna, Italy}

\author[orcid=0000-0002-3005-1349, sname='G\"oran \"Ostlin']{G\"oran \"Ostlin}
\email[]{}
\affiliation{Department of Astronomy, Stockholm University, Oscar Klein Centre, AlbaNova University Centre, 106 91 Stockholm, Sweden}

\author[orcid=0000-0001-9879-7780]{Fabio Pacucci}
\email[]{}
\affiliation{Center for Astrophysics $\vert$ Harvard \& Smithsonian, 60 Garden St, Cambridge, MA 02138, USA}

\author[orcid=0000-0002-9909-3491, sname='Roberta Tripodi']{Roberta Tripodi}
\email[]{}
\affiliation{INAF - Osservatorio Astronomico di Roma, via Frascati 33, I-00078, Monte Porzio Catone, Italy}
\affiliation{IFPU - Institute for Fundamental Physics of the Universe, via Beirut 2, I-34151 Trieste, Italy}

\author[orcid=0000-0002-8853-9611, sname='Cristian Vignali']{Cristian Vignali}
\email[]{}
\affiliation{INAF – Osservatorio di Astrofisica e Scienza dello Spazio di Bologna, Via Gobetti 93/3, I-40129 Bologna, Italy}

\begin{abstract}
Little Red Dots (LRDs) are often modeled as black holes in dense, dust-free gas, whose red continuum arises from a cool pseudo-photosphere (the black hole star scenario; BH$^*$). UNCOVER-A2744-20698 (U20698), an LRD at $z=2.41$, has been proposed as evidence for such a cool continuum. We revisit its NIRSpec/PRISM spectrum independently and find that the data at hand cannot establish whether a cool photosphere is needed at all. However, if it were, the BH$^*$ scenario would make a clear prediction, as the SED should fade along the Rayleigh-Jeans tail beyond the optical peak. We leverage MIRI imaging up to $18\,\mu$m (rest-frame $5.3\,\mu$m) and find instead a strong infrared (IR) excess, $9$--$16\sigma$ above the extrapolated photosphere. This requires hot dust at $T_d\approx846$\,K from a region of $\approx0.1$\,pc, comparable to the dust sublimation radius, emitting at least as much as the optical continuum ($L_{\rm d}/L_{\rm MBB}\approx1.22$) regardless of how the excess is modeled. A pseudo-photosphere cannot power dust as luminous as itself, since this would require the dust to fully cover it and hide it from view. The dust must be heated by a source more luminous than the observed optical continuum. Indeed, we find that U20698 is instead well reproduced by a dust-reddened ($A_V>1.9$\,mag) super-Eddington accretion disk seen at high inclination, as recently proposed for the local LRD analog J1025+1402. Finally, the IR emission of U20698 follows the MIRI stacks of LRDs and has the same shape as that of local Seyfert 1 galaxies, suggesting that LRDs (or at least some of them) may not be deficient in hot dust after all.

\end{abstract}



\section{Introduction} 

Since their discovery with JWST (\citealt{gardner_james_2023}), Little Red Dots (LRDs; \citealt{labbe_population_2023, perez-gonzalez_ceers_2023, kocevski_hidden_2023, matthee_little_2024}) have rapidly taken center stage in extragalactic astronomy, and their nature is still debated. They are characterized by “V-shaped” spectral energy distributions (SEDs), with a blue rest-frame ultraviolet (UV) continuum and a much redder optical one. They often show broad Balmer emission lines (\citealt{matthee_little_2024, greene_uncover_2024, hviding_rubies_2025}), which were immediately linked to accreting, possibly overmassive, black holes (\citealt{pacucci_jwst_2023}). While LRDs can appear more complex than “just a dot” in the rest-frame UV (\citealt{rinaldi_not_2025}), they are extremely compact at rest-frame optical wavelengths (\citealt{hviding_rubies_2025, rinaldi_way_2026}).

Many LRDs also show deep Balmer absorption features (\citealt{matthee_little_2024, kocevski_rise_2025, matthee_engine_2026, juodzbalis_complete_2026}) and prominent Balmer breaks (\citealt{naidu_bhstar_2025, de_graaff_remarkable_2025, ji_blackthunder_2025, taylor_capers-lrd-z9_2025}), both of which can arise in dense gas along the line of sight (\citealt{juodzbalis_jades_2024, inayoshi_extremely_2025}). These properties have generally been interpreted as signatures of rapidly accreting black holes (\citealt{kido_black_2025, ji_blackthunder_2025, taylor_capers-lrd-z9_2025}), but scenarios invoking massive stellar clusters (\citealt{baggen_small_2024, chisholm_little_2026}), very massive stars (\citealt{perez-gonzalez_little_2026}), supermassive stars (\citealt{nandal_supermassive_2026}), or dust-obscured starbursts (\citealt{perez-gonzalez_what_2024, perez-gonzalez_little_2026, inayoshi_critical_2025}) have also been proposed.

One of the most fundamental open questions, and the one at the center of this work, concerns the origin of their red continuum longward the Balmer break, and in particular the role of dust. In the classical active galactic nucleus (AGN) picture, an intrinsically blue accretion-disk continuum is reddened by dust along the line of sight, and the absorbed radiation is re-emitted in the infrared (IR; e.g., \citealt{ramos_almeida_nuclear_2017}). Indeed, the first dense-gas models of LRDs still relied on dust, as the gas produces the Balmer break and absorption while the red optical slope comes from a reddened accretion disk ($A_V\approx2$--$3$\,mag; \citealt{inayoshi_extremely_2025, ji_blackthunder_2025}).

However, LRDs are relatively faint in the far-IR. ALMA has placed only upper limits on their dust emission (\citealt{williams_galaxies_2024, akins_tentative_2026, casey_upper_2025, setton_confirmed_2025}), down to $M_{\rm dust}\lesssim10^{6}~M_\odot$ in stacks (\citealt{casey_upper_2025}).  Yet, one should note that also the vast majority of distant (low metallicity and low mass) galaxies are undetected with ALMA, so this may simply indicate that LRDs are hosted in galaxies typical of their cosmic epoch.
For two of the brightest LRDs the combined ALMA and MIRI limits were found to be in tension with dust-reddened solutions (\citealt{setton_confirmed_2025}). Together with the shape of the optical continuum resembling a cool black holes (with $T\approx 5000~K)$ \citep{de_graaff_little_2025},
this led to the idea that the optical continuum of LRDs is intrinsically red, with little or even no dust at all. 

One of the leading pictures to explain LRDs is the so-called “black hole star” (BH$^*$), where an AGN is enshrouded by dense, dust-free gas, and the optical continuum is shaped by this very dense gas (\citealt{naidu_bhstar_2025}; \citealt{de_graaff_remarkable_2025,de_graaff_little_2025}). This idea has been explored in two ways. In the first, an accretion disk is embedded in dense gas that imprints the Balmer break and absorption features on the transmitted continuum (\citealt{inayoshi_extremely_2025, ji_blackthunder_2025, naidu_bhstar_2025}). In the second, the gas fully thermalizes the radiation of the black hole, and the optical continuum is emitted by a pseudo-photosphere, as in a star. Such an envelope has been modeled as a hydrostatic structure confining the outflow of the black hole (\citealt{kido_black_2025}), as a quasi-spherical super-Eddington accretion flow (\citealt{liu_balmer_2025}), or as the late evolutionary stage of a quasi-star (\citealt{begelman_little_2026}). In these models, the photospheric temperature is regulated by the steep drop of the opacity where hydrogen recombines, and settles at $T \approx 5000$--$7000$\,K almost independently of the accretion rate, in analogy with the Hayashi limit of cool stars (see \citealt{de_graaff_little_2025}), although denser envelopes can produce cooler and redder photospheres (\citealt{liu_balmer_2025}). Observed LRDs indeed cluster around $T \approx 5000$\,K, with a tail toward $T \approx 2000$\,K (\citealt{de_graaff_little_2025}).
It should however be noted that the optical emission of LRDs is rarely reproduced by black body spectrum; the latter typically has to be modified by a wavelength-dependent factor, whose physical interpretation is not clear.

Throughout this paper, we refer to BH$^*$ as this thermalized scenario, namely a dust-free envelope that intercepts all the radiation of the central source and re-emits it isotropically from its photosphere. This is of course an idealization. The models assume a spherical geometry, though the real geometry may be flattened, with lower-density polar channels (\citealt{liu_balmer_2025}; \citealt{lin_discovery_2025}).  Interestingly, fits to individual LRDs and local analogs already combine an envelope spectrum with some dust attenuation (\citealt{kido_black_2025, lin_discovery_2025}; \citealt{liu_synthetic_2026}). Alternatively, the red continuum may be dominated by the nebular recombination emission of the dense gas itself, without any photosphere (\citealt{sneppen_inside_2026, sneppen_paschen_2026}).
Finally, simple dust reddening of an accretion disc, as in classical AGN scenarios, has also been claimed to reproduce well the observed optical emission \citep[e.g.][]{madau_little_2026,brazzini_little_2026,ramos_almeida_galaxy_2026}.
So, distinguishing between these possibilities is crucial, as they might imply very different obscuration geometries, intrinsic bolometric luminosities, and black hole accretion rates (e.g., \citealt{greene_what_2026, madau_little_2026, ramos_almeida_galaxy_2026}).

Most of the models reported above mainly come as outcome of the initial results with MIRI and ALMA. However, the lack of far-IR detections does not rule out dust (e.g., \citealt{brooks_here_2025}; see also  \citealt{chandna_exploring_2026} for simulations). Even a few tens of solar masses of circumnuclear dust may obscure an accretion disk while remaining undetectable at far-IR and submillimeter wavelengths (\citealt{perez-gonzalez_what_2024, pacucci_little_2026, madau_little_2026})\footnote{\citet{perez-gonzalez_what_2024} already discussed the possibility that LRDs are intense sources embedded in dusty regions that emit strongly in the mid-IR but not in the far-IR, i.e., with a dust temperature distribution different from that of local (U)LIRGs (e.g., \citealt{rieke_determining_2009}), which is instead what is typically assumed when interpreting ALMA non-detections (e.g., \citealt{setton_confirmed_2025}).}. Recently, \citet{ramos_almeida_galaxy_2026}, using a JWST stacked spectrum of nearby Seyfert 1 galaxies, reported a dust mass of $10^4\, M_\odot$ for the LRD stack of \citet{perez-gonzalez_little_2026}, consistent with the dust masses of local tori (e.g. \citealt{garciaburillo_2021}).

More importantly, ALMA mainly probes cold dust, and provides limited constraints on the hot component expected around accreting black holes. Moreover, stacking analyses of LRDs with MIRI at $z\gtrsim4$--5 have revealed AGN-like hot-dust emission (\citealt{delvecchio_active_2025, perez-gonzalez_little_2026}) as well as warm dust (\citealt{perez-gonzalez_what_2024}). However, at these redshifts the bulk of the thermal dust emission moves out of the MIRI coverage. At $z>6$, even the reddest MIRI band (F2550W) only reaches rest-frame $\lesssim3.6\,\mu$m, and the far more sensitive F1800W and F2100W bands probe $\lesssim2.6$ and $\lesssim3.0\,\mu$m, respectively, while dust at $T\approx800$--$1200$\,K peaks at rest-frame $\approx3$--$4.5\,\mu$m in $\lambda F_\lambda$. MIRI therefore samples at most the Wien side of the hottest dust and misses any cooler component, with a sensitivity that drops by more than an order of magnitude between F770W and F2550W. Non-detections of high-redshift LRDs in these bands do not necessarily imply an absence of dust (see \citealt{rinaldi_way_2026} for a discussion of the role of current MIRI observations in detecting high-redshift LRDs).

In principle, these limitations can be overcome by studying LRDs at much lower redshifts, where local analogs have been identified (\citealt{lin_discovery_2025, ji_lord_2026, lin_lrds2_2026, park_new_2026}). However, it remains unclear whether these analogs are representative of the high-redshift population or trace a different evolutionary stage.

So, if studying high-redshift LRDs with MIRI remains challenging (see, e.g., \citealt{iani_where_2026}) and it is still unclear whether local analogs are truly representative of their high-redshift counterparts, an alternative route is to investigate LRDs at Cosmic Noon. Indeed, many studies have identified LRDs down to $z\approx2$ (e.g., \citealt{torralba_black_2026, juodzbalis_jades_2024, barro_comprehensive_2026, rinaldi_beyond_2026,bisigello_euclid_euclid_2025}), although finding them at this cosmic epoch is still challenging. For instance, some studies suggest that they are rare below $z\approx4$ (\citealt{ma_counting_2025}), while others find a gentle decline with cosmic time (\citealt{kapoor_little_2026}). Other authors, instead, have suggested that there is no evolution at all between $z\approx4$ and $z\approx2$ (\citealt{loiacono_no_2026}). Therefore, the real picture seems to be extremely complex and observational biases might be one of the reasons behind this still “chaotic” picture of their evolution (see discussion in \citealt{rinaldi_way_2026}).   

Anyhow, these (few) Cosmic Noon LRDs may offer an optimal window to investigate the presence of dust, as their lower redshifts allow leveraging MIRI to investigate their IR emission with much better sensitivity. Among the few known examples, perhaps the most prominent is the “Rosetta Stone” at $z\approx2.26$ (\citealt{juodzbalis_jades_2024}), for which a detection with {\it Spitzer}/MIPS at $24\,\mu$m has been reported and interpreted as evidence for hot-dust emission \citep{brazzini_little_2026}. 

\vspace{3mm}
In this paper, we study UNCOVER-A2744-20698 (U20698 hereafter), an LRD at Cosmic Noon ($z\approx2.41$). U20698 displays the classical hallmarks of LRDs (Figure \ref{fig:rgb_spec}). It is unresolved in F444W, it shows the characteristic “V-shaped” SED (both in photometry and in spectroscopy), and it is not detected in the available X-ray data\footnote{We caution that, since U20698 lies behind the galaxy cluster Abell 2744, the X-ray data at its position are affected by the bright diffuse emission from the hot intracluster medium, which raises the local background and makes the corresponding upper limit less constraining than those typically obtained for LRDs in blank fields.}. This source has recently attracted attention because of an absorption feature at rest-frame $\approx1.4\,\mu$m, which \citet{wang_abs_2026} interpreted as water vapor in a cool ($T\lesssim3000$\,K), dense gas component contributing $\approx30\%$ of the emergent continuum at these wavelengths. This was taken as evidence that the red continuum of this source is intrinsic, in line with scenarios in which LRDs are powered by an optically thick, dust-free gas envelope that radiates thermally. 

Motivated by their result, we revisit the absorption feature using independent reductions of the NIRSpec/PRISM spectrum, finding that both its strength and the need for a cool component depend on the adopted reduction. So, the PRISM spectrum alone does not provide conclusive evidence for an intrinsically cool continuum. As a matter of fact, the question of whether the red continuum of U20698 is intrinsic or dust-reddened is better addressed at longer wavelengths. A dust-free envelope should simply fade beyond its peak. However, any source seen through dust must re-emit the absorbed energy in the IR. The optical shape alone cannot separate these cases, since a dust-reddened blackbody is nearly degenerate with a cooler, unreddened one (\citealt{kido_black_2025}), but the infrared energy budget can. For this reason, we exploit JWST/MIRI imaging in seven bands, from 5.6 to 18\,$\mu$m (PIDs 5578 and 11373), covering rest-frame $\approx 1.6$--$5.3\,\mu$m, to look directly for the hot-dust emission that is not expected in these models.

\vspace{2mm}

The paper is structured as follows. In Section~\ref{sec:data}, we present the dataset used in this work, including the JWST/NIRCam, NIRSpec/PRISM, and MIRI observations. We briefly describe the MIRI and NIRSpec data reduction. In Section~\ref{sec:results}, we present our results. First, we revisit the absorption feature at rest-frame $\approx1.4\,\mu$m (with more details in Appendix). Then, we show how MIRI photometry reveals an IR excess. In Section~\ref{sec:discussion}, we discuss the implications of our findings for the origin of the red continuum of U20698. Finally, in Section \ref{sec:conclusions}, we summarize our conclusions. 

\vspace{2mm}

In this work, we adopt AB magnitudes \citep{oke-gunn83} and a flat $\Lambda$CDM cosmology with $\Omega_m=0.3$, $\Omega_\Lambda=0.7$, and $H_0=\SI{70}{\kilo\meter / \second / \mega\parsec}$.

\section{Data}\label{sec:data} 

\subsection{JWST/MIRI}
The MIRI imaging data used in this work come from two programs: PID 11373 (PIs: K. E. Whitaker, R. Bezanson \& S. H. Price), which observed in the F560W, F770W, F1000W, F1130W, F1280W, F1500W, and F1800W filters, and the {\it MIRI in Clusters} (MIRIC) program (PID 5578; PIs: E. Iani \& P. Rinaldi), which provides additional F770W and F1000W imaging; the latter providing the deepest view of the central region of Abell 2744. All data were reduced following the custom reduction procedure already adopted in \citet{rinaldi_midis_2023}. For a full description of its updated version, we refer the reader to \citet{rinaldi_deciphering_2025}. Briefly, the reduction starts with the calibrated {\tt *\_cal.fits} products generated with the JWST pipeline ({\tt v3.0.0}, {\tt CRDS = jwst\_1584.pmap}), after which a custom pipeline is used to improve the background treatment and the image combination. An initial mosaic is first constructed and used to generate source masks, which are then reprojected onto the individual exposures to build a robust master background. This is a well-known approach for MIRI data (see, e.g., \citealt{perez-gonzalez_what_2024, ostlin_miri_2024, alberts_jwst_2026, alberts_smiles_2024}). This background is subtracted from each exposure after determining the optimal scaling factor, and residual row- and column-dependent patterns are further removed while masking detected sources. The procedure is iterated using refined source masks, including both compact and low-surface brightness emission, before aligning the individual exposures to the UNCOVER astrometric reference frame and producing the final mosaics through outlier rejection and resampling. 

\subsection{Ancillary data}
\subsubsection{JWST/NIRCam}

In this work, we use the public UNCOVER imaging data release for Abell 2744 (\citealt{bezanson_jwst_2024}), which combines deep JWST/NIRCam observations from different programs. This includes JWST/NIRCam imaging from PID 2756 (PI: W. Chen), PID 2561, the \emph{Ultra-deep NIRSpec and NIRCam Observations before the Epoch of Reionization} survey (UNCOVER; PIs: I. Labbé and R. Bezanson; \citealt{bezanson_jwst_2024}), PID 2883, MAGNIF (PI: F. Sun), PID 3538 (PI: E. Iani), PID 4111, the \emph{Medium Bands, Mega Science} survey (MegaScience; PI: K. Suess; \citealt{suess_medium_2024}), and PID 3516, the \emph{All the Little Things} program (ALT; PIs: R. Naidu and J. Matthee; \citealt{naidu_all_2024}). This extensive imaging coverage (with the following bands: F070W, F090W, F115W, F140M, F150W, F162M, F182M, F200W, F210M, F250M, F277W, F300M, F335M, F356W, F360M, F410M, F430M, F444W, F460M, F480M), makes Abell 2744 one of the deepest and best-characterized public JWST lensing fields to date. We refer the reader to \citet{suess_medium_2024} for more details on the dataset.

\begin{figure*}[ht!]
    \centering
    \includegraphics[width=\linewidth]{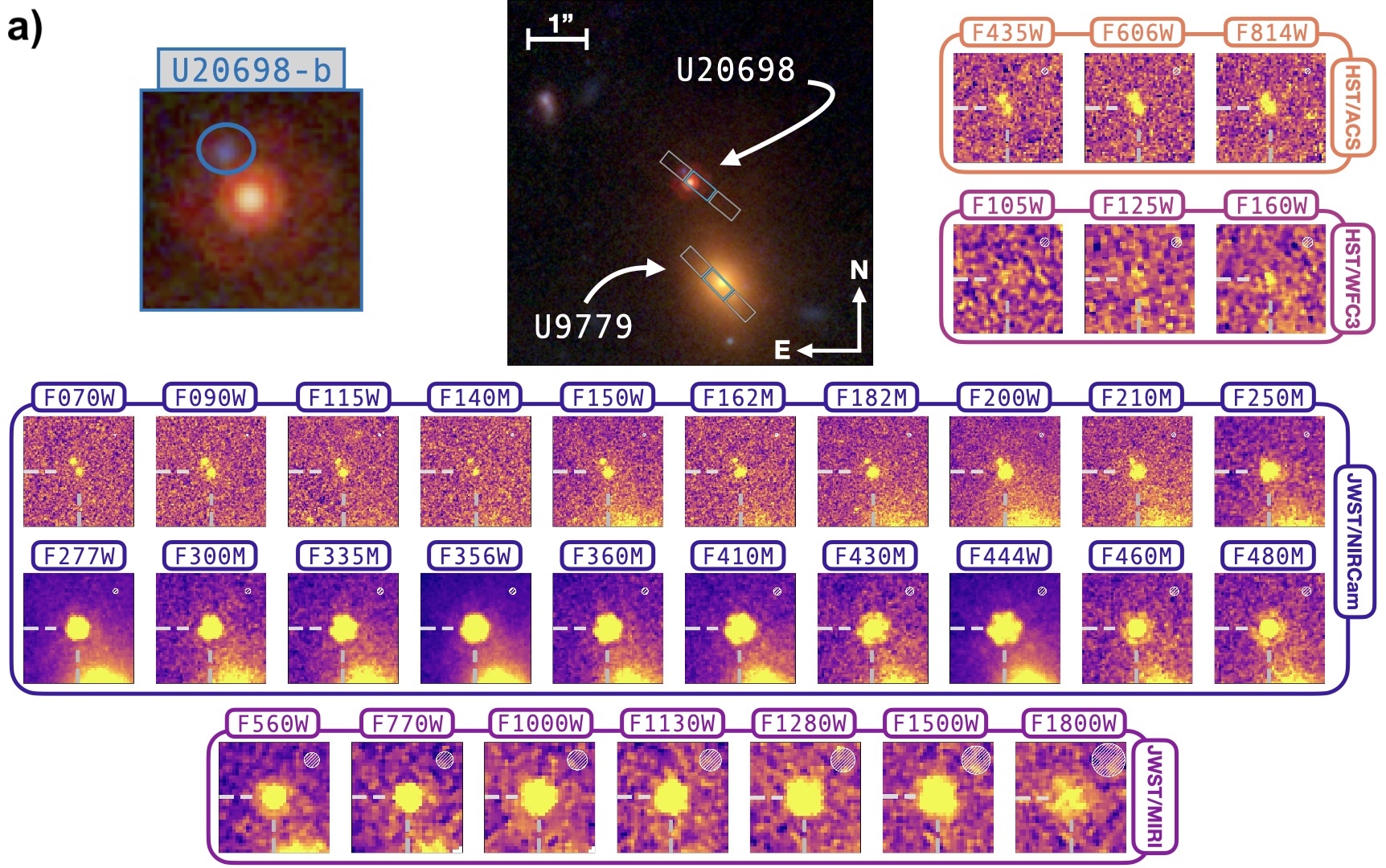} \\
    \includegraphics[width=\linewidth]{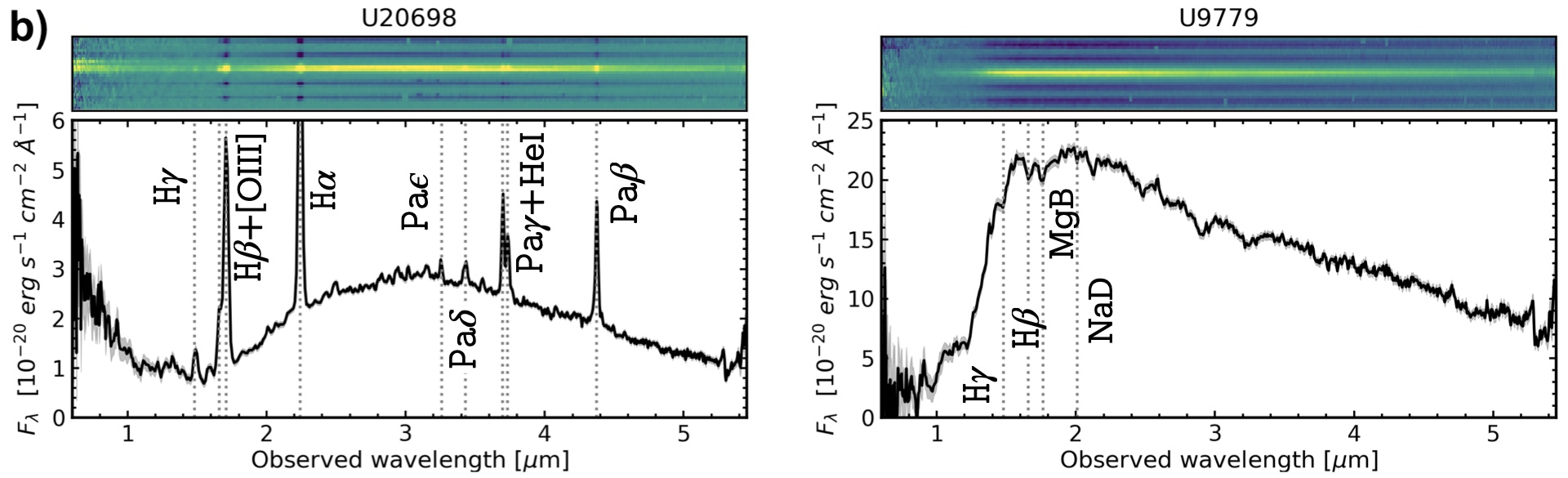}
    \caption{Overview of all the data covering U20698. \textbf{Panel a):} RGB cutout (B: F090W, G: F200W, R: F444W). In the RGB cutout, we show both UNCOVER-A2744-20698 (the LRD) and UNCOVER-A2744-9779 (a quiescent galaxy at the very same redshift as UNCOVER-A2744-20698). In all postage stamps ($2"\times2"$), we show the PSF FWHM as a white hatched circle in the top right corner.
    \textbf{Panel b):} spectra of UNCOVER-A2744-20698 (left) and UNCOVER-A2744-9779 (right). We note that spectra are not corrected for path-loss correction.}
    \label{fig:rgb_spec}
\end{figure*}

\subsubsection{JWST/NIRSpec}
The NIRSpec/MSA data for U20698 were reduced using the latest version of the NIRSpec GTO pipeline, which processes the calibrated count-rate images, performs a pixel-level background subtraction, extracts and rectifies the 2D spectral traces, applies path-loss and flat-field corrections, and combines the individual 1D and 2D spectra using inverse-variance weighting. This reduction also includes an updated, data-driven wavelength correction tied to the intra-shutter position of each target, as well as an extended wavelength calibration beyond the nominal ranges. We refer the reader to \citet{scholtz_jades_2025} for more details.

One has to consider that the way the background is subtracted is a critical step for a source like U20698, which lies within the extended stellar halo of the quiescent galaxy U9779 (see Appendix~\ref{app:water}). For this reason, we produced two independent versions of the spectrum, which differ only in the adopted background subtraction, and we make use of both throughout the paper.

The first one adopts the three-shutter nodding scheme, which is the default strategy of the NIRSpec GTO pipeline. In this observing strategy, each target is placed in a slitlet of three adjacent MSA shutters and observed at three nod positions. The telescope is offset by one shutter between consecutive exposures so that the source falls in a different shutter of the slitlet in each of them. The background in a given exposure is then estimated from the other two, in which the same detector pixels record the nearby sky, and is subtracted pixel by pixel. Although this approach removes the background locally, it can cause self-subtraction when the source extends beyond the nod throw or when a neighboring object contributes to the adjacent shutters, as is the case here. It also increases the noise, because each background estimate is derived from only two exposures of a single slitlet.

The second version of the spectrum adopts, instead, a master background subtraction. This step removes the background emission from the 2D rectified spectrum of the target in each exposure, using a 2D master background spectrum built from that same exposure. In particular, the master background spectrum is created by combining the 2D rectified spectra of empty shutter triplets dedicated to collecting background emission only, and we use only those located in the same MSA quadrant as the target. Since the rectified master background spectrum has the same mapping as the rectified spectrum of the target, we simply subtract the former from the latter. This approach increases the signal-to-noise ratio and avoids any self-subtraction, at the cost of not removing the light that neighboring objects contribute to the shutter of the target.

Hereafter, we refer to these two data products as the nodding and the master-background reductions, respectively.

\begin{deluxetable}{ccc}
\tablecaption{Measured photometry of \lrdname.}
\tablehead{
\colhead{Instrument} & \colhead{Band} & \colhead{Photometry} \\
{} & {} & {[nJy]}
}
\startdata
     HST/ACS\_WFC & F435W & $28 \pm 11$\\
     HST/ACS\_WFC & F606W & $30 \pm 5$\\
     JWST/NIRCam  & F070W & $31 \pm 5$\\
     JWST/NIRCam  & F090W & $34 \pm 3$\\
     JWST/NIRCam  & F115W & $44 \pm 4$\\
     JWST/NIRCam  & F140M & $50 \pm 12$\\
     JWST/NIRCam  & F150W & $76 \pm 5$\\
     JWST/NIRCam  & F162M & $190 \pm 22$\\
     JWST/NIRCam  & F182M & $155 \pm 8$\\
     JWST/NIRCam  & F200W & $248 \pm 12$\\
     JWST/NIRCam  & F210M & $292 \pm 16$\\
     JWST/NIRCam  & F250M & $577 \pm 16$\\
     JWST/NIRCam  & F277W & $725 \pm 13$\\
     JWST/NIRCam  & F300M & $920 \pm 14$\\
     JWST/NIRCam  & F335M & $1104 \pm 16$\\
     JWST/NIRCam  & F356W & $1224 \pm 18$\\
     JWST/NIRCam  & F360M & $1315 \pm 20$\\
     JWST/NIRCam  & F410M & $1383 \pm 16$\\
     JWST/NIRCam  & F430M & $1627 \pm 26$\\
     JWST/NIRCam  & F444W & $1445 \pm 18$\\
     JWST/NIRCam  & F460M & $1482 \pm 24$\\
     JWST/NIRCam  & F480M & $1545 \pm 28$\\
     JWST/MIRI    & F560W & $1755 \pm 26$\\
     JWST/MIRI    & F770W & $2424 \pm 19$\\
     JWST/MIRI    & F1000W & $3714 \pm 35$\\
     JWST/MIRI    & F1130W & $4674 \pm 114$\\
     JWST/MIRI    & F1280W & $5250 \pm 142$\\
     JWST/MIRI    & F1500W & $6513 \pm 188$\\
     JWST/MIRI    & F1800W & $7261 \pm 345$\\
     Spitzer/MIPS & 24$\mu\mathrm{m}$ & \textless~71832\\
\enddata
\tablecomments{Total fluxes (not corrected for magnification; $\mu=1.53\pm0.02$). HST and NIRCam photometry is measured in circular apertures of radius $0.25''$ (HST and NIRCam short-wavelength bands) and $0.35''$ (NIRCam long-wavelength bands) after subtracting the neighboring sources, and corrected to total with STPSF. MIRI photometry is measured in circular apertures of radius $0.35''$ (F560W, F770W), $0.40''$ (F1000W--F1280W), and $0.45''$ (F1500W, F1800W) after subtracting the neighboring sources. The MIPS value is a $3\sigma$ upper limit.}
\label{tab:photometry}
\end{deluxetable}

\section{The peculiar nature of a Little Red Dot at Cosmic Noon}\label{sec:results}
In this section, we delve into the nature of U20698 by tackling a simple question: {\it is its optical continuum intrinsically red, as implied by the absorption feature reported by \citet{wang_abs_2026}, or is dust playing a role?} To address this, we revisit the absorption feature at rest-frame $\approx1.4\,\mu$m by relying on two independent reductions of the NIRSpec/PRISM spectrum. We will see later in the text that we find that the feature is weaker than originally reported by \citet{wang_abs_2026} and that its strength depends on the adopted reduction, meaning that the spectrum alone (at least at the PRISM resolution) cannot tell us whether the continuum of this source is intrinsically cool. For this reason, we leverage the MIRI detections of U20698 to investigate the presence of hot dust, which offers an independent way to answer the same question. Indeed, a cool, dust-free atmosphere is expected to fade beyond its optical peak, whereas the presence of hot dust would show up as an excess at rest-frame $\gtrsim2\,\mu$m.

\subsection{Gravitational lensing magnification}\label{sec:magnification}

U20698 lies behind the outskirts of the Abell 2744 cluster, and its observed fluxes are therefore magnified by gravitational lensing. We estimate the magnification at the position of U20698 and at its spectroscopic redshift using the UNCOVER strong-lensing model of Abell 2744 (\citealt{furtak_uncovering_2023}), in its latest version updated with the spectroscopic redshifts of \citet{price_uncover_2024}. We obtain $\mu=1.53\pm0.02$, where the uncertainty is the standard deviation over the model realizations and does not include systematic uncertainties of the lens model. U20698 lies in a region of low convergence and shear ($\kappa\approx0.19$, $\gamma\approx0.02$), so that the magnification is nearly isotropic ($\mu_{\rm t}/\mu_{\rm r}\approx1.06$) and differential magnification across the source is negligible. Throughout this paper, we report observed quantities, with the corresponding corrected values given in parentheses. We also stress that details of the lensing model and the exact value of $\mu$ affects only the overall luminosities value, but the relative fluxes (and spectral shapes) would remain unaffected. So, our conclusions are not subject to the details of the lensing model.

\subsection{Revisiting the water absorption in U20698}

Recently, \citet{wang_abs_2026} reported an absorption feature at rest-frame $\approx1.4\,\mu{\rm m}$ in two LRDs at Cosmic Noon: U20698 (studied in this work) and WIDE-EGS-2974. They interpreted this feature as molecular water absorption because its wavelength and spectral profile closely resemble the H$_2$O band observed in very cool stellar atmospheres. 
To quantify its strength, we adopt their same index $r_{\rm H_2O}\equiv F_{\rm red}/F_{\rm blue}-1$, where $F_{\rm blue}$ and $F_{\rm red}$ are the median flux densities in two rest-frame windows on the blue side and within the band ($1.300$--$1.320\,\mu$m and $1.353$--$1.373\,\mu$m, respectively), such that more negative values correspond to a stronger absorption. They adopted $r_{\rm H_2O}\leq-0.2$ as the threshold to identify water absorption, and measured $r_{\rm H_2O}=-0.20\pm0.01$ for U20698. As explained by \citet{wang_abs_2026}, this value was chosen to minimize the contamination from sources in which the index is driven by a sloping continuum. However, its exact value is not calibrated against a control sample. Since two closely spaced windows cannot distinguish an absorption band from a steep continuum, in Appendix~\ref{app:water} we quantify how often such values are reached in a large control sample.

Their modeling requires temperatures of $T\lesssim3000\,{\rm K}$ and suggests that a cool, dense component contributes $\approx20\%$ and $\approx30\%$ of the flux at rest-frame $1.4\,\mu{\rm m}$ in WIDE-EGS-2974 and U20698, respectively. Importantly, they found that the spectra are better reproduced by a composite temperature distribution spanning $\approx2000$--$4000\,{\rm K}$ than by the single-temperature thermal emission adopted in some gas-envelope models (see, e.g., \citealt{kido_black_2025, de_graaff_little_2025}). Under this interpretation, the red continuum of at least some LRDs would be intrinsic (i.e., no dust is required), arising from intrinsically cool emitting material. This scenario would reduce the inferred bolometric luminosities by at least one order of magnitude with respect to the dust-reddened case (see also the discussion in \citealt{greene_what_2026}), while molecular absorption features would provide a new probe of the physical conditions within the continuum-emitting gas. So, under their interpreation, such a feature would be a strong argument in favor of an intrinsically red continuum, since water molecules cannot survive above $T \approx 3000$\,K. A dust-reddened accretion disk radiates at much higher temperatures, but a cold absorbing (and dusty) medium along the line of sight (e.g. a classical dusty torus) can potentially produce neutral/molecular absorption features \citep{madau_lordegg_2026}.

Because our analysis is based on an independent reduction of U20698, we explore this feature using our own data products. We do not perform the same test on WIDE-EGS-2974 (we refer the reader to Liu et al. in prep.). To do so, we closely follow the procedure described by \citet{wang_abs_2026}, modeling the observed spectrum as the sum of two {\tt PHOENIX} stellar-atmosphere templates \citep{allard_models_2012}. Both components were allowed to span the same parameter space adopted by \citet{wang_abs_2026}: effective temperature $T_{\rm eff}\in[2000,5500]\,{\rm K}$, metallicity $[{\rm M/H}]\in[-4,0.5]$, and surface gravity $\log(g/{\rm cm\,s^{-2}})\in[0,5.5]$. We note that the {\tt PHOENIX} grid only extends down to $T_{\rm eff}=2300\,{\rm K}$, which therefore sets the effective lower limit of the fit. The $\alpha$-element abundance was fixed to the solar-scaled value. As in \citet{wang_abs_2026}, only the spectral region redward of the inflection point near the Balmer limit is included in the fit, which for U20698 corresponds to rest-frame $0.365$--$1.5\,\mu{\rm m}$, and emission lines are masked. Since at the PRISM resolution emission lines cover most of the rest-frame optical, the width of each mask was scaled with the instrumental line width ($2.5$ and $1.5$ times its FWHM for strong and weak lines, respectively). The templates were smoothed to the wavelength-dependent resolution of the PRISM, linearly interpolated within the {\tt PHOENIX} grid at each likelihood evaluation, and fitted with an independent normalization for each component. The posterior distributions were sampled with {\sc emcee} \citep{foreman-mackey_emcee_2013}. As an initial validation of our implementation, we applied the method to the same DJA spectrum used by \citet{wang_abs_2026}, recovering a cool component at the lower edge of the grid, as they report.

\begin{figure}
    \centering
    \includegraphics[width=\linewidth]{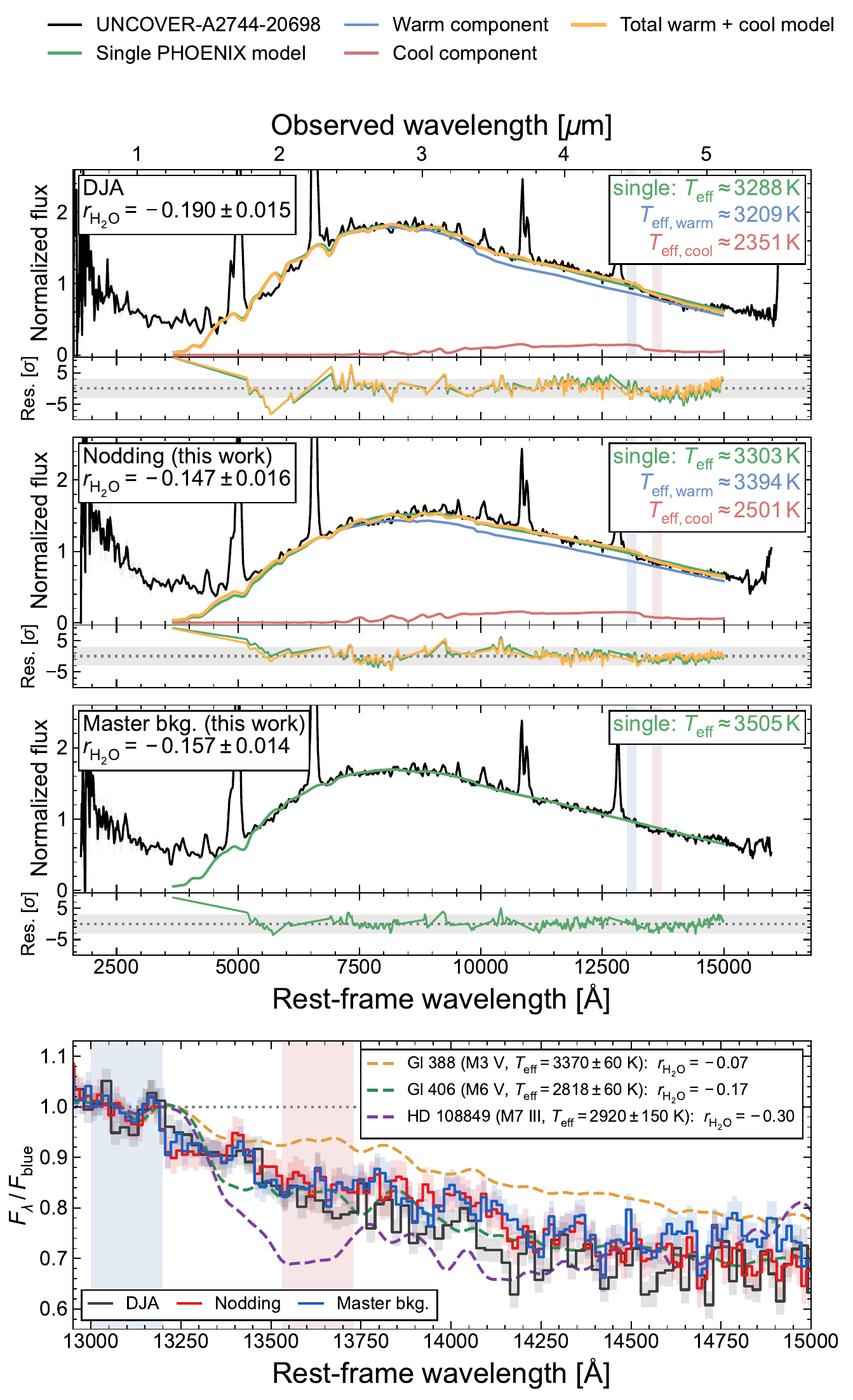}
    \caption{{\tt PHOENIX} modeling of the PRISM spectrum of U20698 for three reductions: DJA (top), and our nodding-subtracted (middle) and master-background (bottom) reductions. In each panel, the observed spectrum (black) is compared with the best-fit single-component model (green) and with the two-component model (orange), together with its warm (blue) and cool (red) components. The models are fitted, and shown, over rest-frame $0.365$--$1.5\,\mu$m only. For the master-background reduction only the single-component model is shown, since a second component does not improve the fit. The effective temperatures and the water index $r_{\rm H_2O}$ are reported in each panel, while the blue and red shaded bands mark the two windows used to compute $r_{\rm H_2O}$. The sub-panels show the residuals in units of $\sigma$, with the gray band marking $\pm3\sigma$. The $r_{\rm H_2O}$ differs between DJA and our reductions. More importantly, the reduction adopting the master background does not require the two-component modeling. {\bf Bottom:} zoom into rest-frame $1.3$--$1.5\,\mu$m, with the three reductions normalized in the blue window. The dashed lines show three cool stars from the IRTF Spectral Library, smoothed to the PRISM resolution, with their effective temperatures and $r_{\rm H_2O}$.}
\label{fig:water_phoenix}
\end{figure}

Figure~\ref{fig:water_phoenix} summarizes the results of three independent fitting experiments. The top panel shows the fit to the publicly available DJA reduction of U20698, while the second and third panels show the results obtained from our independent NIRSpec reductions using nodding subtraction and master background, respectively. In each case, we fitted the rest-frame wavelength interval $0.365$--$1.5\,\mu{\rm m}$ with both single- and two-component {\tt PHOENIX} models. For the master-background reduction only the single-component model is shown, since the second component does not improve the fit. The bottom panel zooms into the region of the absorption feature, comparing the three reductions after normalizing each of them in the blue window used to compute $r_{\rm H_2O}$. For reference, the same panel shows the observed spectra of three cool stars from the IRTF Spectral Library \citep{rayner_infrared_2009}, smoothed to the PRISM resolution. In particular, we show the M3 and M6 dwarfs Gl\,388 and Gl\,406 ($T_{\rm eff}=3370\pm60$ and $2818\pm60\,{\rm K}$; \citealt{mann_how_2015}) and the M7 giant HD\,108849 ($T_{\rm eff}=2920\pm150\,{\rm K}$; \citealt{ohnaka_spatially_2012}).

For the DJA spectrum, a single {\tt PHOENIX} component yields $T_{\rm eff}\approx3290\,{\rm K}$, while the two-component fit returns a warm component at $T_{\rm eff}\approx3210\,{\rm K}$ and a cool component at $T_{\rm eff}\approx2350\,{\rm K}$, i.e., at the lower edge of the grid. Adding the cool component significantly improves the fit. Although this is in agreement with \citet{wang_abs_2026}, we would like to stress an important difference in our result. Indeed, in our fit, the cool component contributes only $\approx7\%$ of the flux in the rest-frame $\approx1.4\,\mu$m, which is well below the $\approx30\%$ reported by \citet{wang_abs_2026}.

Interestingly, the results depend on the adopted reduction. For the nodding-subtracted spectrum, the single-component fit gives $T_{\rm eff}\approx3300\,{\rm K}$ and the two-component fit prefers $T_{\rm eff}\approx3390$ and $\approx2500\,{\rm K}$, with a smaller improvement over a single component than for the DJA spectrum. For the master-background spectrum, instead, a single component at $T_{\rm eff}\approx3510\,{\rm K}$ is sufficient, as adding a second component does not justify the additional free parameters ($\Delta{\rm BIC}\approx-13$). As a matter of fact, a cool component is preferred in two out of three reductions, but in none of them does it carry more than $\approx10\%$ of the flux at these wavelengths. Consistently, the water index goes from $r_{\rm H_2O}=-0.190\pm0.015$ in the DJA spectrum to $-0.147\pm0.016$ and $-0.157\pm0.014$ in our nodding and master-background reductions, respectively. In both cases, our values are above the threshold adopted by \citet{wang_abs_2026} ($r_{\rm H_2O}\leq-0.2$). We note that the spread among the three reductions ($\approx0.04$) is larger than the statistical uncertainty of each measurement.

The bottom panel of Figure~\ref{fig:water_phoenix} shows where these differences might come from. The three reductions agree with each other up to rest-frame $\approx1.35\,\mu$m, while at $\approx1.37$--$1.44\,\mu$m the DJA spectrum lies systematically below ours, by $\approx5$--$10\%$. We also show a comparison with real cool stars. In the M7 giant HD\,108849 and, to a lesser extent, in the M6 dwarf Gl\,406, the water band shows up as a sharp edge at $\approx1.33\,\mu$m followed by a trough and a partial recovery at $\approx1.39\,\mu$m. However, our reductions of U20698 do not show such a structure. One has to consider that $r_{\rm H_2O}$ compares the flux in two windows separated by only $\approx0.05\,\mu$m, and it is therefore sensitive to the slope of the continuum as well as to the presence of an absorption band. Indeed, the M3 dwarf Gl\,388, whose temperature ($3370\pm60\,{\rm K}$) is very similar to the one we infer for U20698 with a single component and which shows very little water absorption, already has $r_{\rm H_2O}=-0.07$. Reaching the values we measure for U20698 with a stellar-like atmosphere requires temperatures as low as that of Gl\,406 ($2818\pm60\,{\rm K}$, $r_{\rm H_2O}=-0.17$), or a much lower surface gravity, as in HD\,108849 ($r_{\rm H_2O}=-0.30$). However, such cool atmospheres also display prominent TiO, VO, and FeH bands at $\approx0.85$--$1.3\,\mu$m, which are not observed in U20698.

All in all, we find that both the strength of the feature at rest-frame $\approx1.4\,\mu$m and the need for a cool ($T\lesssim3000\,{\rm K}$) component depend on the adopted reduction of the PRISM spectrum. In particular, (1) the feature is weaker in our reductions than originally reported, (2) its shape is not distinguishable from a smooth continuum, and (3) a cool component, when preferred by the fit, contributes less than $\approx10\%$ of the flux at rest-frame $\approx1.4\,\mu$m, i.e., at least a factor of three below the value reported by \citet{wang_abs_2026}, and it is not required at all in the master-background reduction.

So, at least with the data in hand, the PRISM spectrum alone cannot establish the presence of water absorption in U20698, which means that deep high resolution data are needed to confirm this feature. More importantly, we would like to note that U20698 lies only 15 pkpc from its massive quiescent companion (U9779; $z\approx2.4115\pm0.0030$, meaning a velocity offset of about $\rm -100 \pm 260\;km/s$ from U20698\footnote{To fit the massive quiescent companion, we made use of {\sc bagpipes} (\citealt{carnall_vandels_2019}) with \citet{bruzual_stellar_2003} templates.}, see Figure \ref{fig:rgb_spec}). The extended stellar halo of U9779 contributes up to $\approx10\%$ of the flux in the shutters covering U20698 (Appendix~\ref{app:water}), further complicating its analysis. In Appendix~\ref{app:water} we further show that depressions of comparable strength are also found in galaxies at similar redshift and SNR that are not LRDs, including the quiescent companion of U20698.

\subsection{What lies beyond the optical? MIRI reveals an IR excess  in U20698}\label{subsect:miri_excess}

As shown in the previous section, the NIRSpec/PRISM spectrum alone cannot establish whether the red continuum of U20698 is intrinsic.  However, we can address the same question in an independent way thanks to MIRI. If the red continuum of U20698 was intrinsic, as proposed by \citet{wang_abs_2026}, this would have direct consequences at longer wavelengths. Indeed, based on the scenarios where the optical continuum is thermal emission from a dense, dust-free optically thick gas envelope, one would expect that the SED beyond rest-frame $1.5\,\mu$m should simply follow the Rayleigh-Jeans tail of the cool photosphere, with no significant (or even not at all) IR excess. 

U20698 is clearly detected in MIRI in all seven bands available in the field (F560W, F770W, F1000W, F1130W, F1280W, F1500W, and F1800W) with $\rm SNR>20$, meaning that we can sample this object from the UV up to $\approx5.3\,\mu$m in the rest frame. The bluest filter (F560W) probes the red tail of the optical continuum, while the remaining six cover the range where the emission from hot dust close to its sublimation temperature, if present, would peak. Although these observations do not reach the longer wavelengths that trace the bulk of the cooler thermal dust emission (as in the local analog; \citealt{lin_discovery_2025, madau_lordegg_2026}), they cover the regime where any hot dust component should peak, opening a largely unexplored portion of LRD SEDs, at least in individual objects.

U20698 is close to other sources, namely U9779 (the massive quiescent companion) and U20698-b, a blue companion. For this reason, we modeled and subtracted all neighboring objects before performing aperture photometry to minimize possible flux contamination. We describe the procedure in detail in Appendix~\ref{app:modeling}. We note that \citet{wang_abs_2026} already pointed out that this close blue companion (i.e., U20698-b) is also detected in the NIRCam grism data from the ALT survey (\citealt{naidu_all_2024}) thanks to He\,{\sc i} emission, thus confirming that they are at the same redshift. In Appendix~\ref{app:modeling}, we further show this, noting that blue companions around LRDs are now routinely detected across all redshifts (e.g., \citealt{rinaldi_not_2025,baggen_26}). We also refer the reader to the recent work by \citet{pacucci_dance_2026} for a discussion of the possible implications of blue companions in the immediate surroundings of LRDs.

Having modeled out any possible source of contamination close to U20698, we measure \lrdname photometry within circular apertures in all the available HST and JWST filters using \texttt{photutils} \citep{bradley_2025}. To account for the strong variation of the point spread function (PSF) with wavelength, the aperture radius was increased from $r=\SI{0.2}{\arcsec}$ to $r=\SI{0.45}{\arcsec}$ going from the NIRCam short-wavelength filters to the NIRCam long-wavelength and MIRI filters. Uncertainties were derived by first drawing random sky apertures of the same size as the photometric aperture in each filter, within a $\SI{10}{\arcsec}\times\SI{10}{\arcsec}$ region around the target and after masking all nearby sources. We measured the uncertainty as the standard deviation of the fluxes measured within the random apertures.

We applied aperture corrections to all HST and NIRCam measurements using the values returned by \textsc{STPSF} (\citealt{perrin_stpsf}), which are close (within 1\%) to those reported for the same filters in JADES DR5 \citep{robertson_jwst_2026}. For the MIRI filters, we instead derived aperture corrections from the encircled-energy calibration files used by the JWST pipeline, which we prefer over \textsc{STPSF} models because the latter tend to underestimate the correction at these wavelengths. The only exceptions are F560W and F770W, for which we adopted the empirical aperture correction derived in JADES DR5 (see Section 5.4 of \citealt{robertson_jwst_2026}).

Finally, we corrected the measured photometry for Galactic extinction. To do so, we retrieved the color excess E(B$-$V) at \lrdname coordinates using the dust maps from \citet{s&f11} provided by the IRSA service\footnote{\url{https://irsa.ipac.caltech.edu/applications/DUST/}}. We then obtained the passband correction using \texttt{dust\_attenuation} \citep{Gordon2024} and adopting the relation from \cite{gordon23} with $R_V = 3.1$. We report the photometry in Tabel \ref{tab:photometry}.

\begin{figure*}[ht!]
   \centering
    \includegraphics[width=\linewidth]{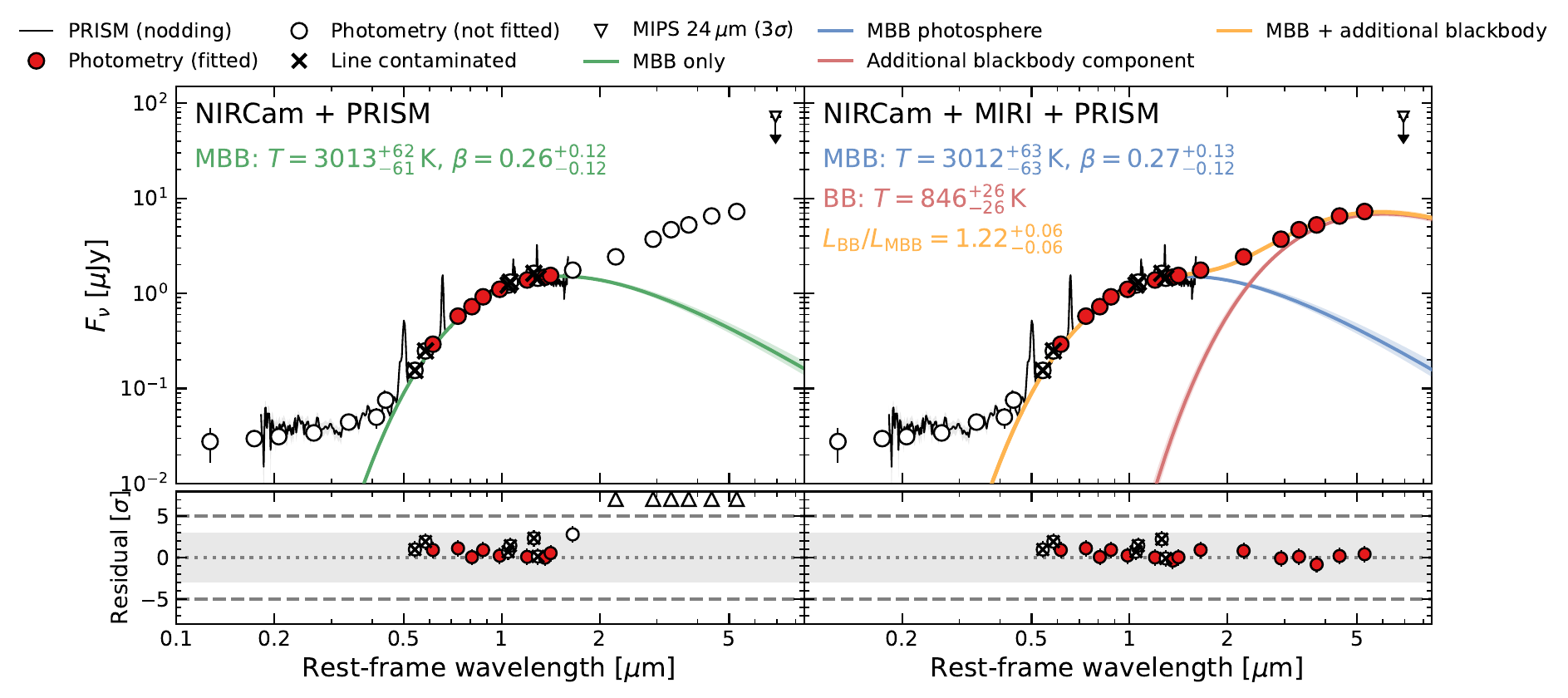}
      \caption{Best-fit models from our MCMC analysis of U20698. The black line shows the NIRSpec/PRISM spectrum (nodding reduction, scaled to the photometry with a first-order polynomial), with its $1\sigma$ uncertainty in gray. Circles show the HST/ACS, JWST/NIRCam, and JWST/MIRI photometry: filled circles are included in the fits, open circles are not. Crosses mark the bands contaminated by line emission, and the downward triangle is the $3\sigma$ upper limit from Spitzer/MIPS at $24\,\mu$m. \textbf{Left panel:} modified blackbody (MBB, green; $T=3013^{+62}_{-61}$\,K, $\beta=0.26\pm0.12$) fitted to the PRISM continuum and the NIRCam photometry only. The MIRI photometry, not included in the fit, lies $3$--$16\sigma$ above the extrapolated MBB (triangles in the residual panel mark points beyond the plotted range). \textbf{Right panel:} MBB (blue; $T=3012\pm63$\,K, $\beta=0.27^{+0.13}_{-0.12}$) and an additional blackbody component (red; $T=846\pm26$\,K) fitted simultaneously to the PRISM continuum and the NIRCam and MIRI photometry; the orange line is their sum, and the two components have $L_{\rm BB}/L_{\rm MBB}=1.22\pm0.06$. Fitting the same data set with the MBB alone is strongly disfavored ($\Delta\mathrm{BIC} = \mathrm{BIC_{MBB}} - \mathrm{BIC_{MBB+BB}} = 521$). Bottom panels show the residuals, $(\mathrm{data}-\mathrm{model})/\sigma$, for the photometry. It is clear that in U20698, beyond the optical, an extra component is indeed needed.}
    \label{fig:fit_bh*}
\end{figure*}

The premise of this section is that the NIRSpec/PRISM spectrum alone cannot tell us whether U20698 holds the “smoking gun” for a cool photosphere. However, if that were the case, the consequences would be visible at longer wavelengths. For this reason, we take the BH* framework (in its dust-free version) at face value and test whether it can reproduce the full SED of U20698 once the MIRI photometry is included. In this framework, the red rest-frame optical continuum of LRDs is thermal emission from the pseudo-photosphere of a dense gas envelope around an accreting black hole. 

Following \citet{de_graaff_little_2025}, we describe this photosphere with a modified blackbody (MBB\footnote{The modified blackbody is used here as an empirical description of the continuum shape. Thermal envelope models instead predict an atmosphere with a single effective temperature, and $\beta$ absorbs any deviation from it (see discussion in \citealt{de_graaff_little_2025}).}), $F_\nu\propto(\nu/\nu_0)^{\beta}B_\nu(T)$, with $\nu_0$ corresponding to rest-frame $1\,\mu$m, and compare two models: a single MBB, i.e., the photosphere alone, and an MBB with an additional pure blackbody (BB) component, accounting for any emission in excess of it. Both are fitted with an MCMC to the photometry and the PRISM continuum, with the emission lines masked and the line-contaminated bands excluded.

\begin{figure*}[ht!]
    \centering
    \includegraphics[width=\linewidth]{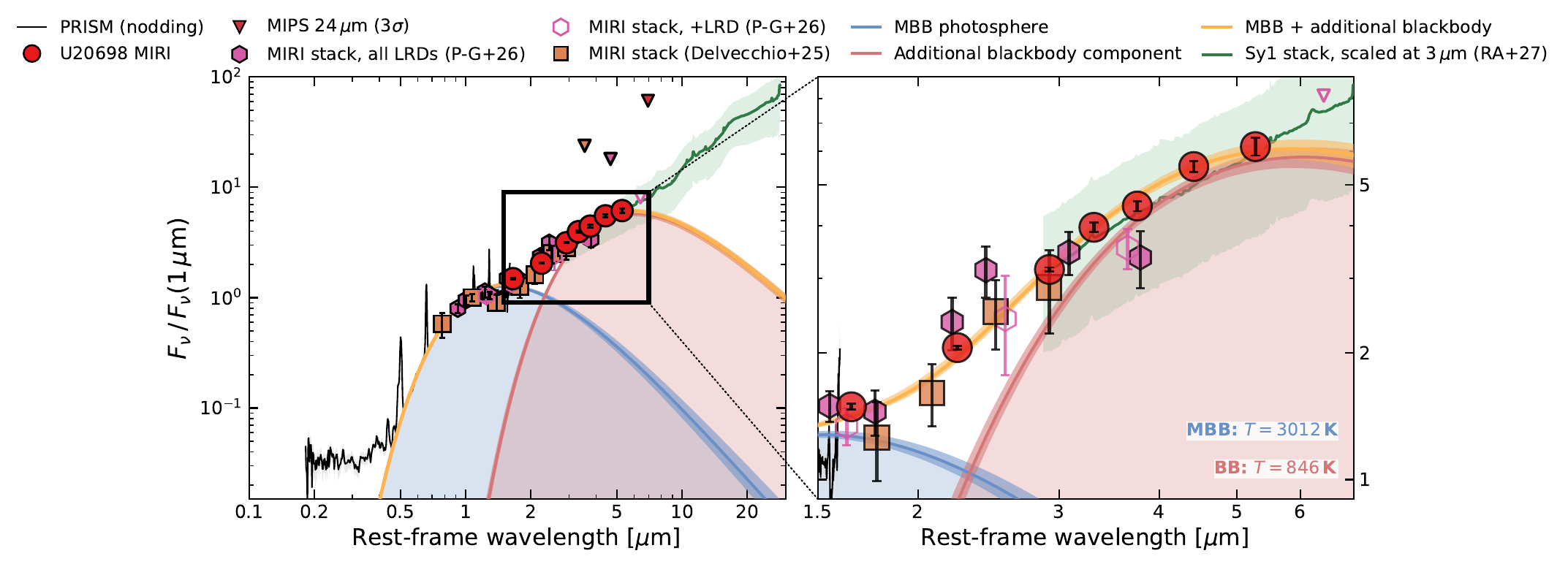}
    \caption{SED of U20698 compared with stacks of LRDs and of type-1 AGN. All data are normalized at rest-frame $1\,\mu$m. The black line shows the NIRSpec/PRISM spectrum and the red circles the MIRI photometry of U20698; downward triangles are $3\sigma$ upper limits at $24\,\mu$m. Hexagons show the MIRI stacks of LRDs of \citet{perez-gonzalez_little_2026} (filled: all LRDs; open: +LRD subsample), and squares the median MIRI stack of LRDs at $z\approx6$ of \citet{delvecchio_active_2025}. The blue and red lines show the MBB and the additional blackbody of our best fit, and the orange line their sum, with shaded areas marking the 16th--84th percentile range. The green line shows the Sy1 stack of \citet{ramos_almeida_galaxy_2026}, with its dispersion shaded, scaled to U20698 at $\lambda_{\rm rest}=3\,\mu$m. In this way, we can look at the comparison that concerns only the shape of the infrared emission, not its strength relative to the optical continuum. The right panel zooms into the region marked by the rectangle. U20698 follows the LRD stacks over the full range sampled by MIRI, meaning that perhaps U20698 represent the average LRD. In particular, its hot dust emission matches the shape of that of type-1 AGN within $10\%$ between 2.9 and $5.3\,\mu$m. If U20698 is really representative of the average LRD, thus its hot dust might be similar to that of Seyfert 1 galaxies.}
    \label{fig:comparison_stack}
\end{figure*}

As shown in the left panel of Figure~\ref{fig:fit_bh*}, a single MBB fitted to the NIRCam photometry and the PRISM continuum ($T=3013^{+62}_{-61}$\,K, $\beta=0.26\pm0.12$, $L_{\rm MBB}=3.9\times10^{43}$\,erg\,s$^{-1}$, corrected for a magnification $\mu=1.53$) reproduces the rest-frame optical continuum, including its flattening toward the near-IR. However, already in F560W ($\lambda_{\rm rest}\approx1.65\,\mu$m), which is not included in the fit, the observed flux lies $2.8\sigma$ ($\approx17\%$) above the model, marking the onset of an excess. Redward of F560W, the extrapolated MBB falls well short of the MIRI photometry, which lies $9$--$16\sigma$ above it in all six remaining bands. The discrepancy grows with wavelength, from a factor of $\approx1.9$ in F770W to $\approx18$ in F1800W. Instead of declining along the Rayleigh-Jeans tail, the flux density keeps rising by a factor of $\approx2.7$ from F770W ($\lambda_{\rm rest}\approx2.2\,\mu$m) to F1500W ($\lambda_{\rm rest}\approx4.4\,\mu$m), and then flattens toward F1800W ($\lambda_{\rm rest}\approx5.3\,\mu$m), well below the MIPS $24\,\mu$m upper limit. Including the MIRI bands in the single-MBB fit does not solve the problem, as the fit is driven to an unphysical solution ($\beta\approx-1.8$) and remains poor. Such an excess has no explanation in the classic BH* picture, where the envelope is dust-free (or at most extremely dust poor).

Therefore, since the pure MBB alone cannot fit the MIRI photometry, we opt for adding a BB component and fit it simultaneously with the MBB to the NIRCam, MIRI, and PRISM data, together with the MIPS upper limit (Figure~\ref{fig:fit_bh*}, right). The MBB remains essentially unchanged ($T=3012\pm63$\,K, $\beta=0.27^{+0.13}_{-0.12}$), while the BB, with $T=846\pm26$\,K, accounts for the whole MIRI excess, matching all seven bands to within $5\%$ ($<1\sigma$). The combined model is strongly preferred over the MBB alone ($\Delta{\rm BIC}=521$). The BB luminosity is comparable to, and slightly larger than, that of the MBB ($L_{\rm BB}/L_{\rm MBB}=1.22\pm0.06$).

However, one could say that a single-temperature BB is only the simplest description of the excess. Therefore, we explored another option (see Appendix \ref{app:dust_tests} for details; Figure~\ref{fig:dust_tests}), and replaced the BB with optically thin modified blackbodies ($\beta_{\rm d}=1$--2), with a distribution of dust temperatures up to sublimation ($\approx1500$\,K), with the clumpy torus models of \citet{fritz_revisiting_2006} and \citet{stalevski_dust_2016}, and with a simple radiative-transfer model of dust in spherical shells around a central source, with the temperature set by energy balance in each shell (always leaving the MBB free). All these models fit the data equally well, and they differ only at $\lambda_{\rm rest}\gtrsim6\,\mu$m, beyond our coverage. 

In all cases, the MBB is unchanged ($T\approx3000$--3070\,K, $\beta\approx0.15$--0.35), dust hotter than 1000\,K contributes at most $\approx10\%$ of the infrared emission, and the additional dust emission component required by the MIRI data is never fainter than the MBB. We find that the dust-to-optical luminosity ratio is $L_{\rm d}/L_{\rm MBB}\approx0.9$--1.2 for single-temperature dust, and $\approx2$--5 for the torus and shell models, which include cooler dust. In the shell model, which links the dust emission directly to its heating source, the best-fit model requires dust emission that is at least $2\text{--}5$ times more luminous than the MBB. Therefore, from these tests, the dust re-radiates as much energy as the putative pseudo-photosphere, or even more. Obviously, this cannot happen if the putative photosphere is the only source of heating, as in the BH* picture, without hiding the photosphere itself. 

Therefore, independently of how the excess is modeled, the MIRI photometry requires {\it always} hot dust heated by a source intrinsically more luminous than the observed optical continuum. We will further discuss this later in the text.

Next, we place U20698 in a broader context by comparing its SED with the MIRI stacks of LRDs of \citet{delvecchio_active_2025} and \citet{perez-gonzalez_little_2026}, normalizing all measurements at rest-frame $1\,\mu$m (Figure~\ref{fig:comparison_stack}). In particular, \citet{perez-gonzalez_little_2026} divided a representative sample of 249 spectroscopically confirmed LRDs into subtypes according to their optical-to-UV luminosity ratio. Their $^-$LRDs and $^+$LRDs, defined as lying within $1\sigma$ below and above the median ($1.8<L_{5100}/L_{2500}<3.1$ and $3.1<L_{5100}/L_{2500}<6.3$, respectively), together make up $\approx60\%$ of the population and represent the typical LRD. Instead, extremely red objects such as The Cliff (\citealt{de_graaff_remarkable_2025}) belong to the reddest tail ($L_{5100}/L_{2500}>6.3$), which represents only $\approx12\%$ of the sample. With $L_{5100}/L_{2500}\approx3$, close to the median stack (2.7), U20698 lies at the boundary between the $^-$LRD and $^+$LRD subtypes. For this reason, we show the $^+$LRD stack alongside that of the full sample in Figure \ref{fig:comparison_stack}. U20698 closely follows all these stacks over the whole range sampled by MIRI. This is extremely interesting, as it shows that U20698 can be regarded as a typical LRD, and that its hot dust emission is likely a common property of the population. Indeed, \citet{perez-gonzalez_little_2026} also found that the MIRI stacks cannot be reproduced by a single MBB, requiring an additional hot dust component, in agreement with our results.

As shown in Figure~\ref{fig:comparison_stack}, the MIRI photometry of U20698 closely follows the near-infrared excess seen in the stacks over the full wavelength range probed by our observations ($\lambda_{\rm rest}\approx1.6$--$5.3\,\mu$m), agreeing with the $+$LRD stack to within $\approx20\%$ in all seven bands. U20698 is not the only individual LRD at Cosmic Noon with an infrared excess. For instance, the Rosetta Stone (\citealt{juodzbalis_jades_2024}, $z\approx2.26$) shows that such an excess at $6$--$8\,\mu$m rest-frame can be present in individual sources. Another remarkable case is the one from \citet{barro_comprehensive_2026}, which is detected up to $5\,\mu$m rest-frame with MIRI, though at higher redshift ($z\approx3.1$).

Finally, we compare the infrared emission of U20698 with that of local type-1 AGN, using the stacked JWST spectrum of nearby Seyfert 1 galaxies of \citet{ramos_almeida_galaxy_2026}. When scaled to U20698 at rest-frame $3\,\mu$m, the Seyfert 1 stack reproduces the shape of the MIRI photometry within $10\%$ from 2.9 to $5.3\,\mu$m (Figure~\ref{fig:comparison_stack}), indicating that the hot dust emission of U20698 has the same spectral shape as that of ordinary type-1 AGN, consistent with the clumpy torus models that fit our data equally well (Appendix~\ref{app:dust_tests}). The strength of this emission relative to the optical continuum, however, is very different. Normalizing the Seyfert 1 stack to the broad H$\alpha$ luminosity accounts for $\approx60\%$ of the observed MIRI flux, within the factor of 1--3 found for LRDs by \citet{ramos_almeida_galaxy_2026}, whereas normalizing it to the optical continuum at 5100\,\AA\ accounts for only $\approx13\%$, which would require the optical continuum to be attenuated by $A_V\approx2$\,mag. This is in agreement with \citet{ramos_almeida_galaxy_2026}, who showed that the disc+torus model of local Seyfert 1 galaxies does not reproduce the optical-to-infrared SED of LRDs, which instead requires a reddened accretion disc ($A_V\approx1.9$\,mag) and a torus with a low reprocessing efficiency ($L_{\rm dust}/L_{\rm bol}\approx0.1$, compared to $\approx0.4$--0.7 in local Seyfert 1 galaxies). In this picture, the dust re-radiates about three times the luminosity of the observed, reddened optical continuum (comparable to what we find for U20698, $L_{\rm d}/L_{\rm MBB}\approx1$--5), but only a small fraction of the intrinsic accretion disc luminosity.

The need for a hot dust component (at $\approx800$--$1400$\,K) has already been reported in individual LRDs at $z\gtrsim5$ (\citealt{ronayne_mega_2026, gentile_quasi-star_2026, leung_exploring_2025, barro_comprehensive_2026}), but at those redshifts MIRI probes only rest-frame wavelengths $\lesssim3.5\,\mu$m, i.e., the Wien side of such a component, where the sensitivity also drops in the longest-wavelength filters. The lower redshift of U20698 instead brings the expected peak of the dust emission within our MIRI coverage, where for $T\approx850$\,K, $\lambda F_\lambda$ peaks at $\lambda_{\rm rest}\approx4.3\,\mu$m (between F1500W and F1800W).

Altogether, this analysis demonstrates that U20698 poses a serious challenge to the BH* picture, at least in its dust-free interpretation. While a thermal pseudo-photosphere reproduces the rest-frame optical continuum, it cannot account for a hot dust component carrying at least as much luminosity as the photosphere itself ($L_{\rm d}/L_{\rm MBB}\gtrsim1$, regardless of how the dust emission is modeled). If it is true that U20698 represents the average LRD out there, then our analysis suggests that they might not be (hot) dust deficient at all. Equally important, this might imply that their optical continuum does not trace the luminosity of the source heating the dust. Nonetheless, without a systematic census of LRDs (in all their flavors; \citealt{perez-gonzalez_little_2026}) at cosmic noon observed with MIRI over the same rest-frame range as U20698 and beyond (i.e., out to $\approx6\text{--}8\,\mu$m), whether U20698 is representative of the population, or an outlier, remains to be established.

\section{Discussion}\label{sec:discussion}

\subsection{The implications of hot dust beyond the optical peak in U20698}
\label{sec:discussion_dust}

Over the last year, U20698 has been regarded as a key object for scenarios in which the optical continuum of LRDs is intrinsically red. For instance, \citet{de_graaff_little_2025} claimed it out as the coldest source of their sample ($T\approx2300$\,K, $\beta_{\rm MBB}\approx2.4$). In their interpretation, such narrow SEDs as a single thermal component with substantial absorption in the Rayleigh-Jeans tail, possibly from broad molecular bands as in cool stars. Later, \citet{wang_abs_2026} interpreted its apparent depression at rest-frame $\approx1.4\,\mu$m as water absorption from cool ($T\lesssim3000$\,K) gas, accounting for $\approx30\%$ of the flux at $1.4\,\mu$m in a two-temperature {\tt PHOENIX} decomposition ($T_{\rm eff}\approx3700$ and $\approx2300$\,K). They concluded that its red continuum is intrinsic (i.e., so not dust-reddened), consistent with an optically thick envelope of gas radiating thermally over a limited range of temperatures, as in quasi-star, black hole star, or super-Eddington accretion models.

Although all these models differ in their details, they all share a common expectation longward of the optical peak. For instance, in the black hole star models of \citet{naidu_bhstar_2025} and \citet{de_graaff_remarkable_2025}, the continuum of an accretion disc is reprocessed by dense gas with little dust ($A_V\approx0.15$\,mag in the fiducial model of MoM-BH*-1). As a result, in these envelope models, the continuum arises from a photosphere at $T_{\rm eff}\approx4000$--7000\,K, analogous to the Hayashi limit of cool stars and only weakly dependent on the accretion rate (\citealt{liu_balmer_2025, kido_black_2025}). In those cases, dust is not included, the emergent spectra are computed only out to $1.3\,\mu$m or assumed to be blackbodies, and the photospheric luminosity equals the total bolometri luminosity by construction. Empirically, \citet{de_graaff_little_2025} found that many LRDs are close to single-temperature blackbodies, with near-infrared continua near the Rayleigh-Jeans limit. A single photosphere would imply that $\lambda F_\lambda$ declines beyond the optical peak, and that the optical continuum traces the bolometric output of the source (see \citealt{greene_what_2026}). 

However, if one assumed a range of photospheric temperatures, the infrared flux would be boosted (\citealt{liu_balmer_2025,wang_abs_2026}). Additionally, dust could form in the cool outer wind of the envelope or in a cold dense shell, by analogy with Type IIn supernovae (\citealt{naidu_little_2026}), although in the latter cases dust formation in the ejecta results in strongly blueshifted and strongly asymmetric broad lines, not seen in LRDs. If this putative dust formed in the envelope is clumpy or asymmetric, it may leave the optical sightlines relatively unobscured (\citealt{ashall_can_2026}), although this should coincidentally happen for all LRDs with hot dust emission. In both cases, the IR emission would be powered by the envelope itself. So, the dust heated by the photosphere can only re-emit the fraction of photospheric light that it intercepts, so that $L_{\rm d}<L_{\rm opt}$ unless the covering is complete; in this case, there should be clear attenuation of the photospheric light.

\subsubsection{A stress test for the BH* scenario with U20698}

\begin{figure}
    \centering
    \includegraphics[width=1\linewidth]{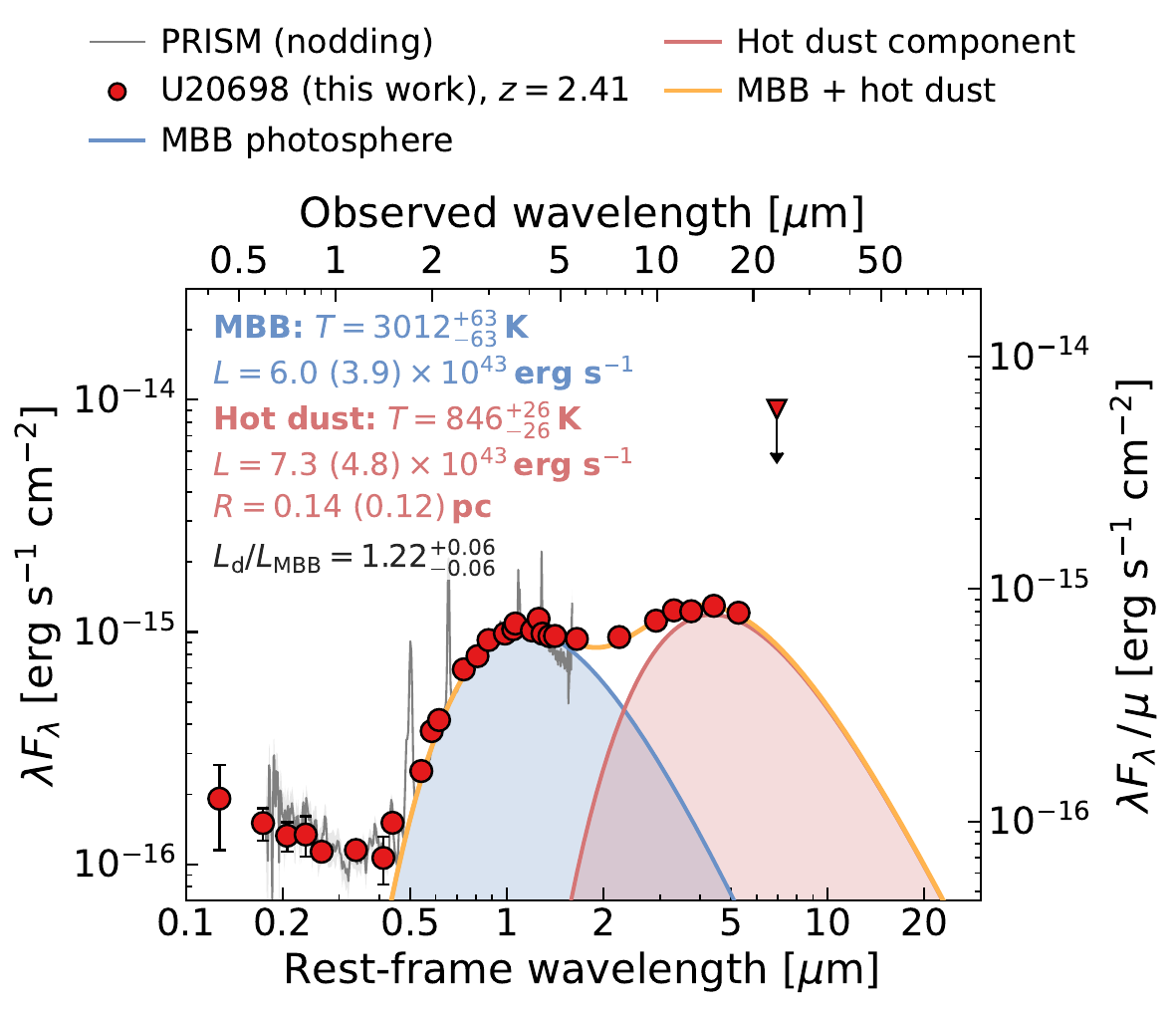}
    \caption{SED of U20698 in $\lambda F_\lambda$. Red circles show the HST, NIRCam, and MIRI photometry, and the gray line the NIRSpec/PRISM spectrum, scaled to match the photometry. The downward triangle is the $3\sigma$ upper limit at 24~$\mu$m from MIPS. The blue and red lines show the MBB and the additional blackbody of our best fit. The right axis the same quantity corrected for the lensing magnification ($\mu=1.53$; Section~\ref{sec:magnification}). For the luminosities and the radius, the labels report the observed values and, in parentheses, those corrected for magnification, while the temperatures and $L_{\rm d}/L_{\rm MBB}$ do not depend on it. Looking at U20698 in $\lambda F_{\lambda}$ is critical, as in this representation equal heights correspond to equal energy per logarithmic wavelength interval. It shows that the IR carries as much energy as the optical, if not more (as in our case).}
    \label{fig:lambdaFlambda_U20698}
\end{figure}

The MIRI observations of U20698 provide a useful way to stress test the scenarios described so far. Indeed, at $z\approx2.41$, the seven MIRI bands adopted in this work sample rest-frame 1.6--$5.3\,\mu$m, where a thermal continuum is expected to fade along its Rayleigh-Jeans tail. However, when we look at the SED in $\lambda F_\lambda$ (Figure~\ref{fig:lambdaFlambda_U20698}), it remains at the level of the optical peak (and it even rises) out to $5.3\,\mu$m. The pseudo-photosphere that describes the optical continuum ($T\approx3000$\,K) underpredicts the MIRI fluxes by a factor that grows from $\approx1.2$ at F560W to $\approx18$ at F1800W, and is strongly disfavored.

Even the cool temperature of U20698 does not help these models. Indeed, a blackbody at 3000\,K peaks later than the $\approx5000$\,K typical of LRDs (\citealt{de_graaff_little_2025}), and still emits as much as its optical peak at rest-frame $2\,\mu$m, as observed. If we were to invoke a range of photospheric temperatures (\citealt{liu_balmer_2025,wang_abs_2026}), this would still not be able to explain U20698. Indeed, even gas at 2000\,K, the coolest atmosphere considered by \citet{wang_abs_2026}, peaks at $\approx1.8\,\mu$m in $\lambda F_\lambda$ and has already dropped by a factor of $\approx4$ at $5.3\,\mu$m. In dense-gas scenarios, part of the IR of LRDs has also been attributed to free-free emission from ionized gas. By analogy with Type IIn supernovae (SNs), \citet{naidu_little_2026} proposed that the IR excesses above the photosphere arise from free-free emission in a dense wind together with newly formed dust (but with the major caveats discussed in the previous section). However, when exploring this scenario (see Appendix \ref{app:dust_tests}; Figure \ref{fig:freefree}), a free-free wind can reproduce the excess only at $T \approx 2450$\,K, where the gas would be neutral though. In turn, the corresponding ionized gas would overproduce both the Balmer and Paschen lines we observe in U20698.

Instead, we find that the IR excess requires emission at $T=846\pm26$\,K from a region with a radius of $\approx0.14$\,pc ($\approx0.12$\,pc). The latter would be more than ten times that of the photosphere invoked by those models ($\approx0.01$\,pc). We remind the reader that these temperatures are typical of the hot circumnuclear dust in AGN (see, e.g., \citealt{duras_wissh_2017}), and that this size is comparable to the dust sublimation radius expected at these luminosities (see, e.g., \citealt{barvainis_hot_1987, gravity_image_2020}).

Another way to look at this is to focus on the energy budget (see also \citealt{ramos_almeida_galaxy_2026}). Indeed, the dust radiates $L_{\rm d}=7.3\times10^{43}$\,erg\,s$^{-1}$ ($4.8\times10^{43}$\,erg\,s$^{-1}$), i.e., $L_{\rm d}/L_{\rm MBB}=1.22\pm0.06$. Since dust does not generate its own luminosity, if it is heated by the photosphere and covers a fraction $C$ of the sky as seen from the source, it re-radiates at most $L_{\rm d}=C\times\,L_{\rm MBB}$. A clumpy or asymmetric distribution that leaves our line of sight unobscured, as proposed by \citet{ashall_can_2026} for instance, should have $C<1$ and therefore $L_{\rm d}<L_{\rm MBB}$. However, this is below what we measure. Even reaching $L_{\rm d}\approx L_{\rm MBB}$ would require complete covering, which would hide or redden the photosphere. If that were true, it would be against the premise that the optical continuum is intrinsic. In any case, it would still fall short of the observed ratio. This means that dust in U20698 emits more energy than what it would be available in reality from the photosphere.

Interestingly, this is not specific to U20698. In the three local LRD analogs of \citet{lin_lrds2_2026}, the dust components emit $\approx2$, $\approx21$, and $\approx26$ times the luminosity of the optical pseudo-blackbody (their Table~D.1), as already noted for J1025+1402 by \citet{ramos_almeida_galaxy_2026} and \citet{madau_lordegg_2026}, although part of the coldest emission may be powered by the host galaxy. Similarly, from the temperatures and luminosity-equivalent radii reported by \citet{ashall_can_2026} for their two sources, we derive $L_{\rm d}/L_{\rm ph}\approx2.4$--3.4 and $\approx8$--10, respectively, where the ranges reflect their two dust compositions (see their Section 4.1 and Table 1). So, in the LRDs for which the dust emission has been well characterized so far, a photosphere heating its own dust would require a covering factor larger than unity (i.e., $C>1$).

\citet{ashall_can_2026} noted that grains may also be heated by shocks or by collisions with the gas, so that the photosphere need not be the only source of the dust luminosity. In U20698, however, a mechanical origin would require a power at least as large as the entire luminosity of the photosphere, so that the optical continuum would not trace the energy output of the source in any case. In this regard, we can follow the interesting analogy with SNs proposed by \citet{naidu_little_2026}. For instance, in SN~2006jc the newly formed dust emitted several times the optical luminosity of the supernova, being powered by the radiative cooling of the post-shock gas (\citealt{smith_dust_2008}). However, the “freshly” forming dust is observed close to its condensation temperature ($\approx1600$--2300\,K; \citealt{smith_dust_2008, gall_rapid_2014}). In the case of U20698, dust hotter than 1000\,K contributes at most $\approx10\%$ of $L_{\rm d}$ (Appendix~\ref{app:dust_tests}). Moreover, as already  mentioned, when dust forms within or behind the region where the emission lines arise, it progressively suppresses their red wings, more strongly at shorter wavelengths, and shifts their peaks to the blue (\citealt{smith_dust_2008, gall_rapid_2014}). However, to the best of our knowledge, the broad Balmer lines of LRDs and LRD-like sources are highly symmetric (\citealt{rusakov_diverse_2026}), with blue and red wings consistent within $\lesssim10\%$. The few significant asymmetries are redward (\citealt{sneppen_inside_2026}), i.e. opposite of what is expected by the scenario of dust formation in the envelope. Additionally, as already mentioned, this scenario, in order to leave the optical continuum intrinsically red and not dust-reddened, would still require that all dust forms in regions that avoid our line of sight, coincidentally for all LRDs.

Finally, \citet{ashall_can_2026} could not exclude that the dust pre-existed. In that case, it would have to be heated by a source more luminous than the observed photosphere. However, if that were true, then this would align with the scenario explained in the next section.

\subsubsection{An alternative to the BH$^*$ scenario to explain U20698: a dust-reddened accreting black hole}\label{sec:agn_reddened}

When looking at the energy budget, we find that we need a heating source that is more luminous than the optical continuum we observe to explain U20698. The simplest way to reproduce this is that the optical red continuum of U20698 is not the intrinsic one (\citealt{greene_what_2026}), but is attenuated and reddened by dust, as proposed by \citet{ramos_almeida_galaxy_2026} and \citet{madau_lordegg_2026}. 

As a first-order test, we repeated our fit by replacing the MBB with a pure blackbody behind a dust screen (SMC extinction curve; \citealt{gordon_quantitative_2003}), keeping the additional BB for the hot dust, and sampled the posterior distribution with \texttt{emcee}. As already shown for the stacked SED of LRDs (\citealt{kido_black_2025}), the optical continuum alone cannot constrain the attenuation, since any $A_V$ between 0 and $\approx4.8$\,mag reproduces the photometry equally well with a correspondingly hotter intrinsic blackbody. However, the screen must absorb at least the energy re-emitted by the hot dust, and this requires $A_V>1.9$\,mag at 97.5\% confidence. The intrinsic continuum then has $T\gtrsim4600$\,K and $L\gtrsim1.35\times10^{44}$\,erg\,s$^{-1}$ ($8.8\times10^{43}$\,erg\,s$^{-1}$). This would be about twice what we observe, while the dust component is unaffected ($T\approx830$--$910$\,K).

Interestingly, this is the same attenuation found by \citet{ramos_almeida_galaxy_2026} for the average LRD. They showed that the accretion disc and torus model that reproduces local Seyfert~1 galaxies cannot explain at the same time the optical and IR emission of the LRD stack of \citet{perez-gonzalez_little_2026}, which instead requires a reddened disc ($A_V=1.9$~mag) and a torus with a low covering factor ($C_T=0.08\pm0.01$). In their model, the dust emits $\approx2.8$ times the luminosity of the observed, reddened disc, but only $\approx0.17$ of the intrinsic one. 

\begin{figure}
    \centering
    \includegraphics[width=1\linewidth]{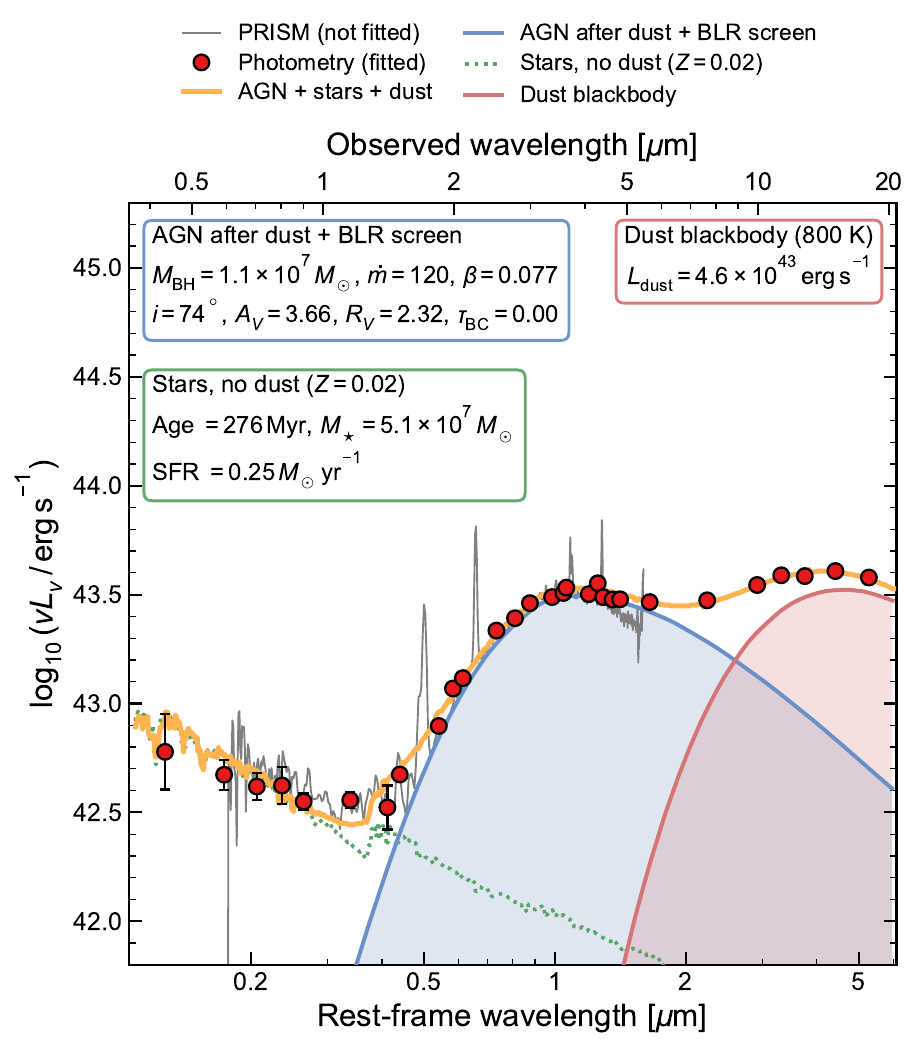}
    \caption{SED fit of U20698 with a rapidly accreting AGN, stars, and dust, shown in the rest frame at $z=2.4126$ and corrected for lensing magnification ($\mu=1.53$). Red circles show the broadband photometry used in the fit, with $1\sigma$ error bars, while the gray NIRSpec/PRISM spectrum is shown for comparison only. The orange curve is the total fitted continuum. The top axis gives the observed wavelength. The AGN is described by the black-hole mass $M_\mathrm{BH}$, the dimensionless accretion rate $\dot{m}\equiv\dot{M}/\dot{M}_\mathrm{Edd}$ with $\dot{M}_\mathrm{Edd}\equiv10\,L_\mathrm{Edd}/c^{2}$, the ratio of gas to total pressure in the disk $\beta\equiv P_\mathrm{gas}/P_\mathrm{tot}$, and the inclination $i$ measured from the disk axis. Dust attenuation is described by the $V$-band attenuation $A_V$ and the total-to-selective ratio $R_V\equiv A_V/E(B-V)$. The model includes Balmer-continuum absorption by a broad-line-region screen along the line of sight, whose optical depth $\tau_\mathrm{BC}$, defined just blueward of the Balmer edge, is effectively zero in the best fit. For the stellar population, $Z$ is the metallicity, SFR the constant star formation rate, the age the time since star formation began, and $M_\star$ the surviving stellar mass.}
    \label{fig:madau_fit}
\end{figure}

A similar physical model was proposed by \citet{madau_lordegg_2026} for the local LRD analog J1025+1402 (or the Egg/Lord). In their picture, LRDs are super-Eddington accretors seen at high inclination through a clumpy dusty medium, with young stars providing the UV light. For J1025+1402 they found $i=73^\circ$, $\dot m=80$, $A_V=2.8$~mag with a steep extinction curve ($R_V=2.2$), and hot dust re-radiating only $\approx2\%$  of the disc luminosity (although they acknowledged that the covering of cooler dust can be higher), but $\approx1.3$ times the observed optical bump. Therefore, they concluded that the observed optical bump cannot be the intrinsic heating continuum, which is the same conclusion reached by us. 

The same model reproduces the full SED of U20698, from the rest-frame UV to the MIRI bands (Figure~\ref{fig:madau_fit}). After correcting for the lensing magnification ($\mu=1.53$), the best fit has $M_{\rm BH}=1.1\times10^{7}~M_\odot$, $\dot m=120$, $i=74^\circ$, and $A_V=3.66$~mag with $R_V=2.32$. U20698 has the same inclination and a similarly steep extinction curve as found for J1025+1402, but with a larger attenuation. The stellar population (solar metallicity, age of 276 Myr, $M_\bigstar=5.1\times10^{7}\;M_\odot$, ${\rm SFR}=0.25~M_\odot\,\rm yr^{-1}$) dominates only the rest-frame UV, while the MIRI bands are reproduced by a blackbody at 800 K with $L_{\rm d}=4.6\times10^{43}~\rm erg\,s^{-1}$, consistent with our estimate once corrected for magnification ($4.8\times10^{43}~\rm erg\,s^{-1}$) and comparable to the observed optical continuum, as in J1025+1402. We also note that $A_V$ is larger than in the test above simply because an accretion disc is intrinsically bluer than a blackbody, so that our $A_V\approx2$~mag can be regarded as a lower limit.

Therefore, whether the intrinsic source is an accretion disc or a photosphere much hotter than observed, the dust is heated by a source that is more luminous than the optical continuum we observe. The hot component we detect corresponds to $\approx1~M_\odot$ ($\approx0.7~M_\odot$) of dust, i.e., $0.4$--$4.5~M_\odot$ ($0.3$--$2.9~M_\odot$) depending on the adopted opacity, and our data allow up to $\approx100~M_\odot$ ($\approx70~M_\odot$) of cooler dust ($T\gtrsim300$~K) emitting beyond our coverage (Appendix~\ref{app:dust_tests}). Both values are orders of magnitude below the limits set by ALMA for LRDs ($M_{\rm dust}\lesssim10^{6}~M_\odot$; \citealt{casey_upper_2025}). Interestingly, if distributed uniformly at the radius of the hot component, even this small mass would produce $A_V\approx10$--80\,mag, well above the $A_V\approx2$--4\,mag we require. The dust must therefore be clumpy or cover the source only partially, in line with the low covering factors discussed above and with the non-spherical geometries proposed for LRDs (\citealt{ramos_almeida_galaxy_2026, madau_lordegg_2026, lin_discovery_2025}).

\subsection{U20698 in the context of other LRDs}\label{sec:context}

U20698 is not the only LRD with an IR excess, nor the one with the reddest rest-frame near-IR colors. For instance, \citet{barro_cliff_2025} showed that the rest-frame $[1-3~\mu{\rm m}]$ color is a simple diagnostic of dust emission when only a few MIRI bands are available. On average, the LRDs detected at F1800W have a median $[1-3~\mu{\rm m}]\approx1.5$~mag, and only $\approx20\%$ of them are compatible with negligible dust emission. In our case, U20698 has $[1-3~\mu{\rm m}]\approx1.3$~mag, (i.e., it is a typical MIRI-detected LRD in this respect), in line with its agreement with the MIRI stacks (Figure~\ref{fig:comparison_stack}).

\begin{figure*}
    \centering
    \includegraphics[width=1\linewidth]{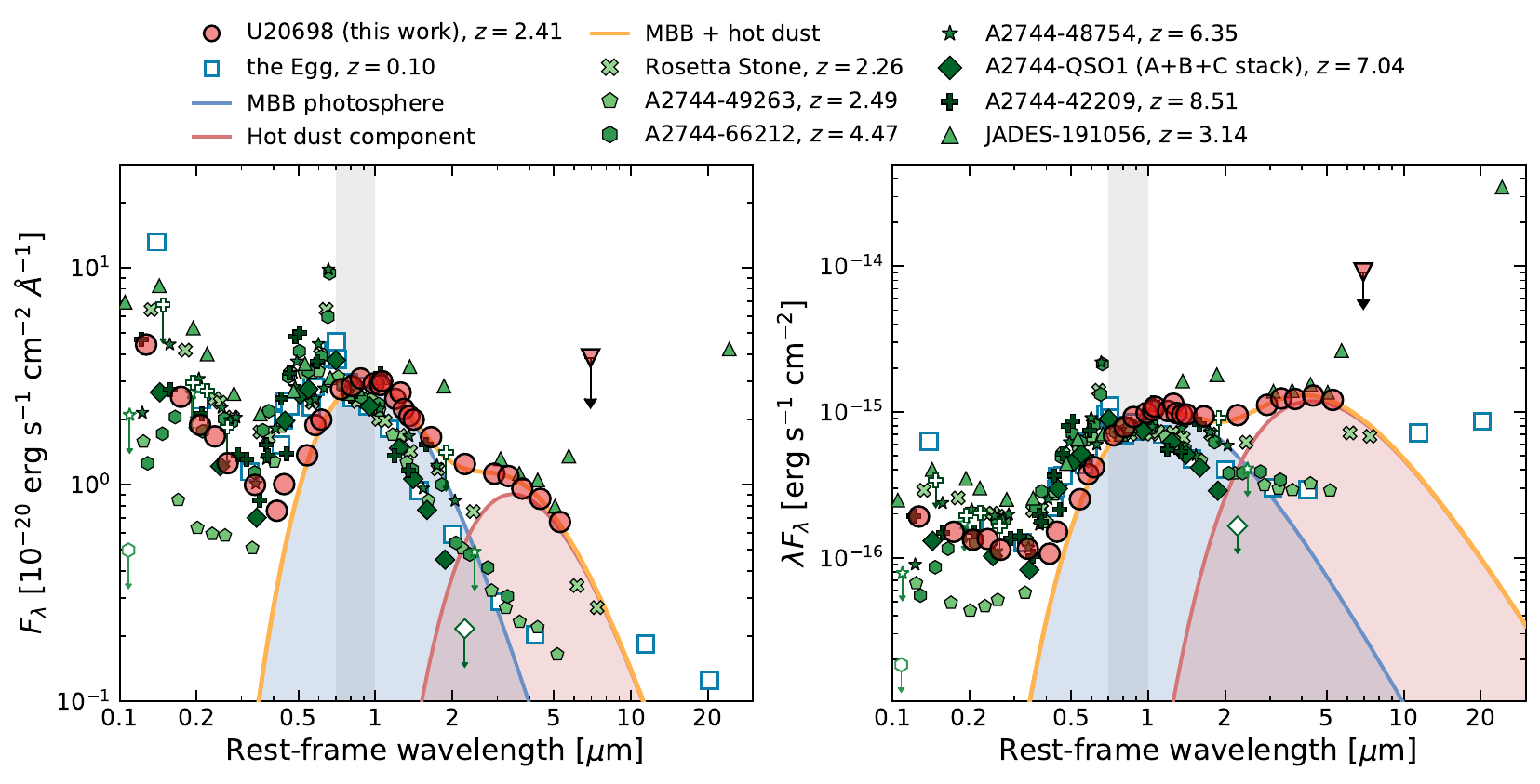}
    \caption{SED of U20698 compared with (some) LRDs with MIRI coverage, in $F_\lambda$ (left) and $\lambda F_\lambda$ (right). All SEDs are normalized at $\lambda_{\rm rest}=0.7$--$1~\mu$m (gray band). Red circles show the photometry of U20698, and the downward triangle its $3\sigma$ upper limit at 24~$\mu$m from MIPS. The blue and red lines show the simple MBB and the additional blackbody of our best fit, respectively. Open blue squares show the Egg (\citealt{lin_discovery_2025}), while green symbols show the Rosetta Stone (\citealt{juodzbalis_jades_2024}), JADES-191056 (\citealt{barro_comprehensive_2026}), and the UNCOVER LRDs A2744-49263 (\citealt{weibel_black_2026}), A2744-66212 (\citealt{labbe_unambiguous_2024}), A2744-48754 (\citealt{weibel_black_2026}), A2744-QSO1 (stack of images A, B, and C; \citealt{furtak_high_2024, ji_blackthunder_2025, iani_where_2026}), and A2744-42209 (\citealt{kokorev_uncover_2023}). Open green symbols with arrows are $3\sigma$ upper limits. For clarity, error bars are not shown for all sources. In particular, for the Rosetta Stone $21\mu$m detection is available in the MIRI data from PID 5407 (PIs: G. Leung, R. Endsley and S. Finkelstein; see \citealt{leung_miri_2026}), that were reduced with our MIRI pipeline (\citealt{rinaldi_deciphering_2025}). The IR behavior of these LRDs is strikingly different. However, it is important also to note that a proper comparison is hampered for some of the LRDs because of the different redshifts.}
    \label{fig:lrd_seds}
\end{figure*}

In Figure~\ref{fig:lrd_seds} we compare the SED of U20698 with some other LRDs with MIRI coverage, normalized at $\lambda_{\rm rest}=0.7$--$1~\mu$m. However, we want to stress that this is a very simple comparison as we considered some examples from the literature (e.g., The Rosetta Stone, JADES-191056, and the Egg; \citealt{juodzbalis_jades_2024, barro_comprehensive_2026, lin_discovery_2025}) together with some of the LRDs in the UNCOVER field, namely A2744-49263 ($z=2.49$; \citealt{weibel_black_2026}), A2744-66212 ($z=4.47$; \citealt{labbe_unambiguous_2024}), A2744-48754 ($z=6.35$), A2744-QSO1 ($z=7.04$; \citealt{furtak_high_2024, ji_blackthunder_2025, iani_where_2026}), and A2744-42209 ($z=8.51$; \citealt{kokorev_uncover_2023}). 

Nonetheless, at first glance, one can identify two groups. Some sources, such as A2744-49263 and A2744-66212, have flat near-IR colors ($[1-3~\mu{\rm m}]\approx0.2$--0.3~mag), and so does J1025+1402 (\citealt{lin_discovery_2025}), whose dust emission emerges only beyond $\approx3~\mu$m. Others have a clear excess already at $1$--$3~\mu$m, like U20698, the Rosetta Stone (\citealt{juodzbalis_jades_2024}), and JADES-191056 (\citealt{barro_comprehensive_2026}). The latter is particularly interesting, since its MIRI photometry overlaps with that of U20698 at $\lambda_{\rm rest}\approx3$--$5~\mu$m and then keeps rising toward longer wavelengths, where \citet{barro_comprehensive_2026} found warm dust at 50--100~K. 

The most interesting case, perhaps, is A2744-49263 (\citealt{weibel_black_2026}), which lies at almost the same redshift as U20698 ($z=2.49$), has the same MIRI coverage, and is magnified by a similar factor ($\mu=1.50$). If we fit it with the same model, with $\beta$ fixed to the value of U20698, its hot dust has a temperature of $T=825^{+37}_{-33}$\,K and a luminosity of $L_{\rm d}=8.7\times10^{43}$\,erg\,s$^{-1}$ ($5.8\times10^{43}$\,erg\,s$^{-1}$), from a region with a radius of $\approx0.17$\,pc ($\approx0.14$\,pc). These values are very similar to those of U20698. However, its optical continuum is about four times more luminous ($L_{\rm MBB}=2.5\times10^{44}$\,erg\,s$^{-1}$, or $1.7\times10^{44}$\,erg\,s$^{-1}$), it peaks at shorter wavelengths ($\lambda\approx0.7~\mu$m in $F_\lambda$, compared to $\approx0.9~\mu$m for U20698), and it shows a sharp rise across the Balmer limit that is absent in U20698. Indeed, its dust emits only $L_{\rm d}/L_{\rm MBB}=0.35\pm0.02$ of the optical continuum, so about three times less than in U20698. However, it should be noted that this LRDs share the same SED as the local Egg/Lord until the rest frame wavelength where they are both sampled ($\approx5\mu m$) - but at longer wavelengths (not observed in A2744-49263) the SED of The Lord/Egg rises again, resulting in a dust emission bump that is as energetic as the optical observed bump. Therefore, it may well be that A2744-49263 is characterized by a similar SED, hence with a $L_{\rm d}/L_{\rm MBB}$ ratio much higher than currently inferred.

It would be tempting to interpret these differences as a sequence in dust content, where a “later” optical peak implies more attenuation and therefore more IR emission. However, this is not what is seen in the LRD population, where the sources with bluer optical colors are those with redder near-IR colors, while the reddest ones show little evidence of dust emission (\citealt{barro_cliff_2025}). The few sources shown in Figure~\ref{fig:lrd_seds} show a much more complicated picture, but again still tentative as a much larger sample with a homogeneous coverage at rest-frame wavelengths is needed. For instance, the Rosetta Stone has a near-IR excess similar to that of U20698 while its optical continuum peaks at shorter wavelengths. Therefore, the diversity of these SEDs at IR wavelengths seems to require at least two parameters (i.e., one that shapes the optical continuum and one that sets the IR emission). This is what one would expect in the framework of \citet{madau_little_2026, madau_littlered_2026} and \citet{madau_lordegg_2026}, in which LRDs are super-Eddington AGN seen through an anisotropic distribution of clumpy dust concentrated around the equatorial plane (see also \citealt{ramos_almeida_galaxy_2026}).

At the population level, the LRD luminosity function requires a modest covering factor ($\langle C_{\rm dust}\rangle\approx0.2$) that decreases toward higher luminosities (\citealt{madau_littlered_2026}). Within this picture, the simplest way to explain the differences between U20698 and A2744-49263 is a different amount of dust close to the accretion disc. A larger covering factor of dust near sublimation would make our sightline more likely to cross several clouds (\citealt{madau_littlered_2026}), reddening the optical continuum, and would at the same time reprocess a larger fraction of the intrinsic light, as suggested by the larger $L_{\rm d}/L_{\rm MBB}$ of U20698 ($\approx1.2$, compared to $\approx0.35$). Since the two sources have similar hot-dust luminosities, this would also imply that A2744-49263 is intrinsically more luminous, in line with the lower covering factors expected at higher luminosities (\citealt{madau_littlered_2026}). Orientation may also matter. In this framework the dense BLR gas has a modest covering factor ($C_{\rm BLR} \approx 0.1$) and is more concentrated toward the equatorial plane than the dust, so that strong Balmer breaks arise only along near-equatorial sightlines that cross this gas, whereas intermediate inclinations give reddened continua in which the break is diluted (\citealt{madau_little_2026}). U20698 would correspond to the latter case, while A2744-49263, which shows a Balmer break but a bluer optical continuum, would require a sightline closer to equatorial, crossing less dust than in U20698.

Nevertheless, we stress that this picture is merely speculative. A statistical census of LRDs covering the same rest-frame wavelengths would be the best way to test it. To do so, there exist two ways. The first one is to focus on the low-$z$ analogs of LRDs; however, this means that we should assume that they are the same “beasts” we observe at much higher redshifts. The second is to focus on Cosmic Noon LRDs, where MIRI (up to F2550W) can help us to sample their SED in the rest-frame up to $6\text{--}8\mu$m, as in the case of the Rosetta Stone (\citealt{juodzbalis_jades_2024}).

\section{Summary and conclusions}\label{sec:conclusions}

In this paper, we have studied U20698, an LRD at $z=2.41$ behind Abell~2744 ($\mu=1.53$), combining HST, JWST/NIRCam, NIRSpec/PRISM, and MIRI imaging in seven bands. We summarize our main results below.

\begin{itemize}
    \item We revisit the absorption feature at the rest-frame $\approx1.4\,\mu$m reported by \citet{wang_abs_2026}. Applying their method to the same public DJA spectrum, we recover an index consistent with theirs ($r_{\rm H_2O}=-0.19$) and a cool component at the lower edge of the PHOENIX grid. However, in our two independent reductions of the PRISM spectrum the feature is shallower ($r_{\rm H_2O}=-0.15$ and $-0.16$). In any case, a cool ($T\lesssim3000$\,K) component contributes less than $\approx10\%$ of the flux at these wavelengths, and it is not required at all in the master-background reduction. Compared with a control sample of 2965 galaxies at $1<z<2.5$, whose median index is $r_{\rm H_2O}=-0.07$, U20698 is somewhat unusual but not unique, lying below the 2.5th percentile of sources with comparable data quality. Systematics at the red end of the PRISM spectrum, contamination from the quiescent companion U9779, and a contribution from evolved stars could each account for part of the signal, and none of them can be excluded with the data at hand. Therefore, while water absorption from cool gas remains an intriguing possibility, NIRSpec/PRISM data do not allow us to regard this feature as conclusive evidence for a cool photosphere.

    \item When MIRI photometry is added, it reveals a strong IR excess. When taking the BH$^{*}$ at face value, a modified blackbody can reproduce the optical continuum, but the MIRI fluxes lie 9--16$\sigma$ above its extrapolation, by a factor that grows from $\approx2$ in F770W to $\approx18$ in F1800W. We find that such an excess is described by hot dust at $T=846\pm26$\,K, from a region of $\approx0.1$\,pc comparable to the dust sublimation radius, emitting at least as much as the optical continuum ($L_{\rm d}/L_{\rm MBB}=1.22\pm0.06$, and $\approx2$--5 when cooler dust is included). We find that this result does not depend on how the dust emission is modeled. More importantly, the SED of U20698 follows the MIRI stacks of LRDs from \citet{perez-gonzalez_little_2026} and \citet{delvecchio_active_2025}. Interestingly, its hot-dust emission has the same shape as that of local Seyfert~1 galaxies (\citealt{ramos_almeida_galaxy_2026}).

    \item The IR excess cannot be explained within the BH$^{*}$ scenario in its dust-free formulation. In $\lambda F_\lambda$, the IR SED of U20698 stays at the level of the optical peak out to $5.3\,\mu$m. On the contrary, a photosphere at $\approx3000$\,K, or even a range of photospheric temperatures down to 2000\,K, would rapidly fade at such wavelengths. We find that the dust lies at $\approx0.1$\,pc, therefore an order of magnitude larger than the putative BH* photosphere, but comparable to the sublimation radius of typical AGN. Importantly, dust would emit more energy than the photosphere could supply. If dust were heated by the envelope, it should only re-emit the light it intercepts. If so, emitting as much as the photosphere would require a complete covering, which would in turn hide or redden the photosphere itself.

    \item A dust-reddened accreting black hole explains the full SED of U20698. The energy budget requires the dust to be heated by a source more luminous than the observed optical continuum, which must therefore be attenuated (as also found for LRD stacks; \citealt{ramos_almeida_galaxy_2026}). A blackbody behind a dust screen requires $A_V>1.9$\,mag, an intrinsic temperature $T\gtrsim4600$\,K, and an intrinsic luminosity at least twice the observed one. A super-Eddington accretion disc seen at high inclination through clumpy dust (\citealt{madau_lordegg_2026}) reproduces the whole SED. We stress that a thermal envelope is not excluded as such, but it must be hotter than observed and reddened by dust, which however removes the main motivation for an intrinsically red continuum.

    \item When compared with other LRDs with MIRI coverage (although a very small subsample), we find that IR properties of LRDs are diverse. Some sources, such as A2744-49263, A2744-66212, and J1025+1402 (the Egg/Lord), have flat near-IR colors. Instead, others, such as U20698, the Rosetta Stone, and JADES-191056, show a clear excess already at 1--3\,$\mu$m. The most interesting comparison comes from A2744-49263, as it has almost the same redshift as U20698. Although both share similar properties (e.g., hot dust with very similar $T$ and $L$), the optical continuum of A2744-49263 is four times brighter, it shows a Balmer break, and its dust emits only $L_{\rm d}/L_{\rm MBB}\approx0.35$. We speculate that this diversity requires at least two parameters, one shaping the optical continuum and one setting the IR emission. 

\end{itemize}

If U20698 is representative of the average LRD, as its agreement with the MIRI stacks suggests, LRDs may not be (hot) dust deficient at all, and their optical continuum may not trace the luminosity of their central source, with direct consequences for their bolometric luminosities and black-hole accretion rates (\citealt{greene_what_2026}).

Our results also highlight a limitation of current studies of hot/warm dust in LRDs, which mostly focus on the high-redshift population. At $z\gtrsim5$, existing MIRI surveys are shallow at the longest wavelengths, and even the reddest bands only reach rest-frame $\lesssim3.5$--$4\,\mu$m (i.e., the rising side of any hot-dust component). This leaves their temperature, luminosity, and thus the energy budget, poorly constrained (see the case of A2744-QSO1; \citealt{iani_where_2026}). These limitations do not apply at Cosmic Noon, where MIRI covers rest-frame $\approx1.5$--$8\,\mu$m, across the peak of the hot dust, and LRDs are bright enough to be individually detected in all bands, as U20698 demonstrates. Therefore, a systematic MIRI imaging census of LRDs at Cosmic Noon (extending to F2100W and F2550W) is needed to establish how common sources like U20698 are and to map the diversity of their IR properties.

\begin{acknowledgments}

The authors thank Jorryt Matthee and Hollis Akins for useful discussions.

This work is based on observations made with the NASA/ESA/CSA James Webb Space Telescope, obtained at the Space Telescope Science Institute, which is operated by the Association of Universities for Research in Astronomy, Incorporated, under NASA contract NAS5-03127. The JWST data presented in this article were obtained from the Mikulski Archive for Space Telescopes (MAST) at the Space Telescope Science Institute. Support for Program number \#5578 provided through a grant from the STScI under NASA contract NAS5-03127.

This work makes use of JWST/NIRCam imaging from PIDs 2561 (UNCOVER; PIs: I. Labbé and R. Bezanson), 2756 (PI: W. Chen), 2883 (MAGNIF; PI: F. Sun), 3516 (ALT; PIs: R. Naidu and J. Matthee), 3538 (PI: E. Iani), and 4111 (MegaScience; PI: K. Suess), JWST/NIRSpec PRISM spectroscopy from PID 2561, and JWST/MIRI imaging from PIDs 5578 (MIRIC; PIs: E. Iani and P. Rinaldi), 11373 (PIs: K. E. Whitaker, R. Bezanson, and S. H. Price), and 5407 (PIs: G. Leung, R. Endsley, and S. Finkelstein). We thank the teams of these programs for designing their observations, which made possible this work.

This work is also based on observations made with the NASA/ESA Hubble Space Telescope, obtained from the data archive at the Space Telescope Science Institute, which is operated by the Association of Universities for Research in Astronomy, Inc., under NASA contract NAS5-26555.

This work is based in part on archival data obtained with the Spitzer Space Telescope, which was operated by the Jet Propulsion Laboratory, California Institute of Technology, under a contract with NASA. This research has made use of the NASA/IPAC Infrared Science Archive, which is funded by the National Aeronautics and Space Administration and operated by the California Institute of Technology.

Some of the data products presented here were retrieved from the Dawn JWST Archive (DJA). DJA is an initiative of the Cosmic Dawn Center (DAWN), which is funded by the Danish National Research Foundation under grant DNRF140.

PR, LJF, AJT, SLF, and JC acknowledge support from the University of Texas at Austin Cosmic Frontier Center. 

JAM acknowledge support by grant PID2024-158856NA-I00 from the Spanish Ministry of Science and Innovation/State Agency of Research MCIN/AEI/10.13039/501100011033 and by “ERDF A way of making Europe”.

JAM, LC, and PGPG acknowledge support by grant CSIC/BILATERALES2025/BIJSP25022.

LF acknowledges support from the INAF 2023 mini-grant “Exploiting the powerful capabilities of JWST/NIRSpec to unveil the distant Universe”

ID acknowledges financial support from the INAF project "U-JOIN: Unveiling the Jet-Outflow Interplay in Normal galaxies"

CRA acknowledges support from the Agencia Estatal de Investigaci\'on of the Ministerio de Ciencia, Innovaci\'on y Universidades (MCIU/AEI) under grant ``Local windows into the most extreme phases of black hole growth'', with reference PID2025$-$176305NB$-$I00, and the European Regional Development Fund (ERDF).

KIC acknowledges funding from the Dutch Research Council (NWO) through the award of the Vici Grant VI.C.212.036.

ACG acknowledges support from NASA through STScI grants JWST-GO-8051 and JWST-GO-10830

RM acknowledges support by the Science and Technology Facilities Council (STFC), by the ERC through Advanced Grant 695671 “QUENCH”, and by the UKRI Frontier Research grant RISEandFALL. RM also acknowledges funding from a research professorship from the Royal Society.

PGP-G acknowledges support from grant PID2022-139567NB-I00 funded by Spanish Ministerio de Ciencia e Innovaci\'on MCIN/AEI/10.13039/501100011033, FEDER, UE.

SC acknowledges support by European Union’s HE ERC Starting Grant No. 101040227 - WINGS.
\end{acknowledgments}





%
\facilities{HST (ACS), JWST (NIRCam, NIRSpec, MIRI), Spitzer (MIPS)}

\software{
        astropy \citep{2013A&A...558A..33A,2018AJ....156..123A,2022ApJ...935..167A},
        bagpipes \citep{carnall_vandels_2019},
        CIGALE \citep{boquien_cigale_2019},
        Claude (Anthropic),
        emcee \citep{foreman-mackey_emcee_2013},
        matplotlib \citep{hunter_2007},
        msaexp \citep{brammer_msaexp_2023},
        NumPy \citep{harris_2020},
        photutils \citep{bradley_2025},
        PyNeb \citep{luridiana_pyneb_2015},
        SciPy \citep{virtanen_2020}
          }


\appendix

\section{The significance of the water absorption feature and possible explanations for its nature in U20698}\label{app:water} 

In this section, we perform an additional test to answer the following question: {\it how often is a comparable feature recovered in unrelated sources using the same methodology?} To explore this, we selected all NIRSpec/PRISM spectra in the CAMPFIRE archive (Akins \& Taylor et al. in prep.) with visually secure spectroscopic redshifts in the range $z_{\rm spec}\approx1\text{--}2.5$, for which the relevant rest-frame windows are covered by the PRISM. For objects observed more than once, we kept the spectrum with the highest SNR, for a total of 5132 sources. We then measured $r_{\rm H_2O}$ following the same procedure adopted for U20698, and retained only measurements with a median SNR\,$>5$ per pixel in both the blue and the red windows, leaving 2965 sources in the control sample. To explore whether the index depends on the nature of the sources, we classified them using rest-frame $UVJ$ colors measured from the spectra themselves, as quiescent, dusty star-forming ($V-J>1.2$), or star-forming (e.g., \citealt{muzzin_evolution_2013, spitler_exploring_2014}). We stress that this classification is only meant as a first-order separation of the sample.

\begin{figure}
    \centering
    \includegraphics[width=\linewidth]{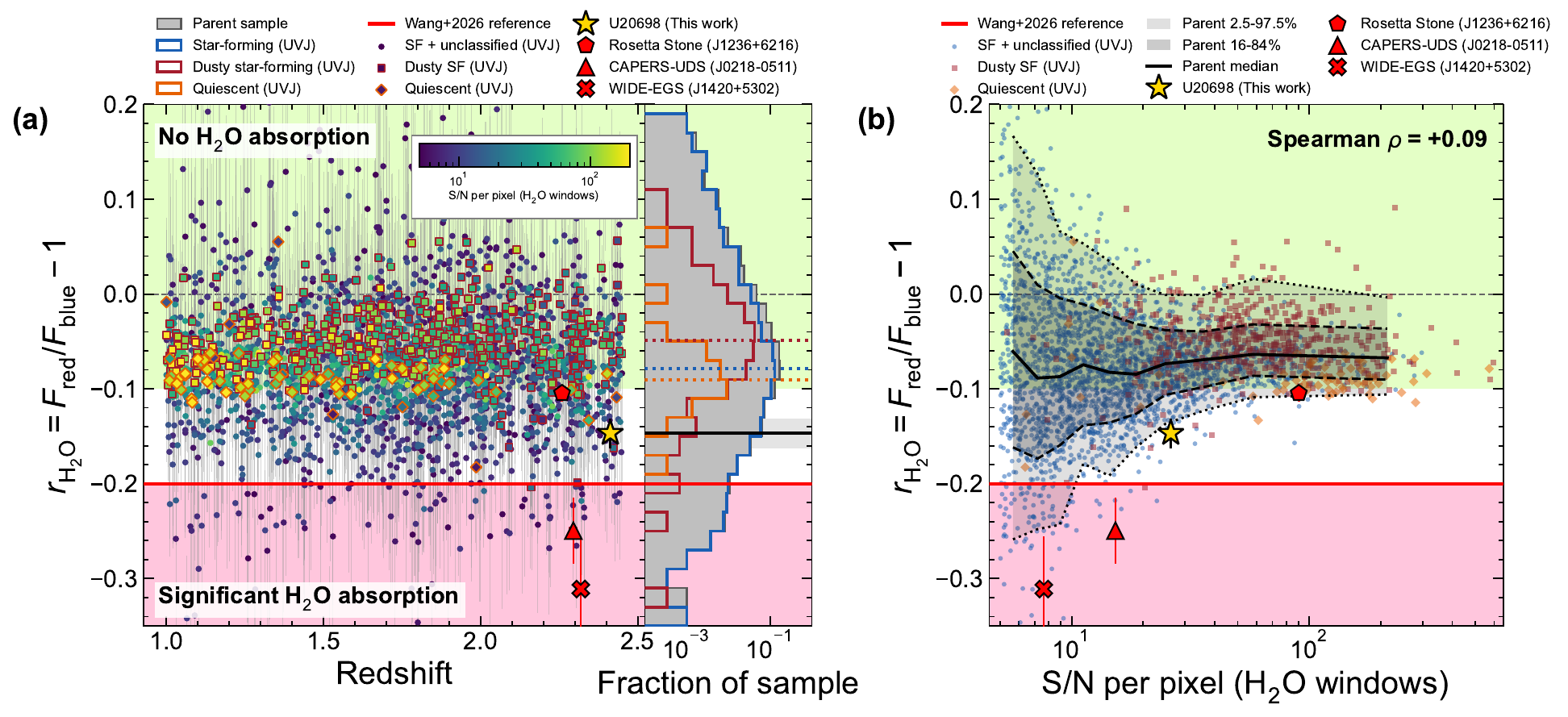}
    \caption{The $r_{\rm H_2O}$ index of \lrdname compared with a parent sample of galaxies with NIRSpec/PRISM spectra at $1 < z < 2.5$. \textbf{Left:} $r_{\rm H_2O}$ as a function of redshift, color-coded by the SNR per pixel in the two windows used to compute the index. Symbols indicate the $UVJ$ classification: star-forming and unclassified (circles), dusty star-forming (squares), and quiescent (diamonds). The side panel shows the corresponding distributions, with dotted lines marking the median of each class and the black line the value measured for \lrdname. \textbf{Right:} $r_{\rm H_2O}$ as a function of SNR. The solid line is the running median of the parent sample, and the shaded areas enclose the 16th--84th and 2.5th--97.5th percentiles. In both panels, the yellow star is \lrdname, the red symbols are the LRDs from \citet{wang_abs_2026}, and the red horizontal line marks their threshold ($r_{\rm H_2O} \leq -0.2$). The green and pink regions highlight where no absorption and significant absorption are expected, respectively.}
    \label{fig:rh2o_parent}
\end{figure}

If the depression measured in U20698 were unusual, similarly negative values of $r_{\rm H_2O}$ should be rare among unrelated sources at comparable redshifts. Figure~\ref{fig:rh2o_parent}a shows $r_{\rm H_2O}$ as a function of redshift, together with its distribution for the full control sample and for each $UVJ$ class, while Figure~\ref{fig:rh2o_parent}b shows $r_{\rm H_2O}$ as a function of the SNR in the two windows. In both panels, U20698 is marked by a gold star, and the threshold of $r_{\rm H_2O}=-0.2$ adopted by \citet{wang_abs_2026} to identify significant water absorption by a red line. From these two plots, we notice three things:
\begin{itemize}
\item 90\% of the control sample has $r_{\rm H_2O}<0$, with a median of $-0.07$ that is independent of SNR (Spearman $\rho=+0.09$) and similar across all $UVJ$ classes ($-0.08$, $-0.05$, and $-0.09$ for star-forming, dusty star-forming, and quiescent galaxies, respectively). This is consistent with a stellar continuum declining in $F_\lambda$ between the two windows, and it is the same value we measure for the M3 dwarf Gl\,388 (Figure~\ref{fig:water_phoenix}), which shows very little water absorption. This latter comparison is important because it tells that a weak water absorption is difficult to identify with this index, since a declining continuum can produce similarly negative. Dusty sources show less negative values, as expected from dust reddening flattening the continuum \citep{calzetti_dust_2000}.
\item Sources below the $r_{\rm H_2O}=-0.2$ threshold do exist (3.1\% of the sample), but they are exclusively low-SNR spectra. Indeed, their fraction drops from 10\% at SNR\,$\approx5$--8 to zero above SNR\,$\approx30$. Visual inspection shows that these are mostly blue star-forming galaxies whose values are driven by noise, steep continua, or Pa$\beta$ emission leaking into the blue window at the low resolution of the PRISM.
\item While 15\% of the full control sample has $r_{\rm H_2O}$ lower than U20698, this fraction drops to 1.6\% (9 out of 571 sources) when considering only sources with comparable SNR (SNR\,$\approx20\text{--}40$), placing U20698 below the 2.5th percentile of the control distribution at its SNR. Interestingly, the other LRDs in the control sample also fall below the median. The Rosetta Stone from \cite{juodzbalis_jades_2024} ($r_{\rm H_2O}=-0.105\pm0.009$ at SNR\,$\approx90$) lies at the lower envelope of the high-SNR population, while CAPERS-UDS J021802.39$-$051121.8 and GTO-WIDE-EGS J142030.42+530254.1 reach $r_{\rm H_2O}=-0.25$ and $-0.31$, respectively, but at SNR\,$\approx15$ and 8, and with strong Pa$\beta$ emission adjacent to the blue window.
\end{itemize}

All in all, when compared with unrelated sources of similar data quality, U20698 is unusual but not unique. Its index is only $\approx0.08$ below the value set by the declining continuum of normal galaxies, and comparable, or even stronger, depressions are recovered in unrelated sources. However, the comparison with the other LRDs at Cosmic Noon reveals a tentative trend, in which $r_{\rm H_2O}$ becomes less negative as the SNR increases, i.e., the better the data, the further these sources move from the values expected for a significant water absorption. We caution, however, that this trend relies on four sources only, which, in addition, may well have different temperatures, and therefore we refrain from drawing any firm conclusion from it. Collecting a much bigger spectroscopic sample of LRDs at Cosmic Noon ($z<2.5$) is therefore imperative.

\vspace{2mm}

Finally, we discuss three (possible) scenarios that could explain what we observe in U20698; none of which can be excluded with the data in hand.

\begin{figure}
    \centering
    \includegraphics[width=0.9\linewidth]{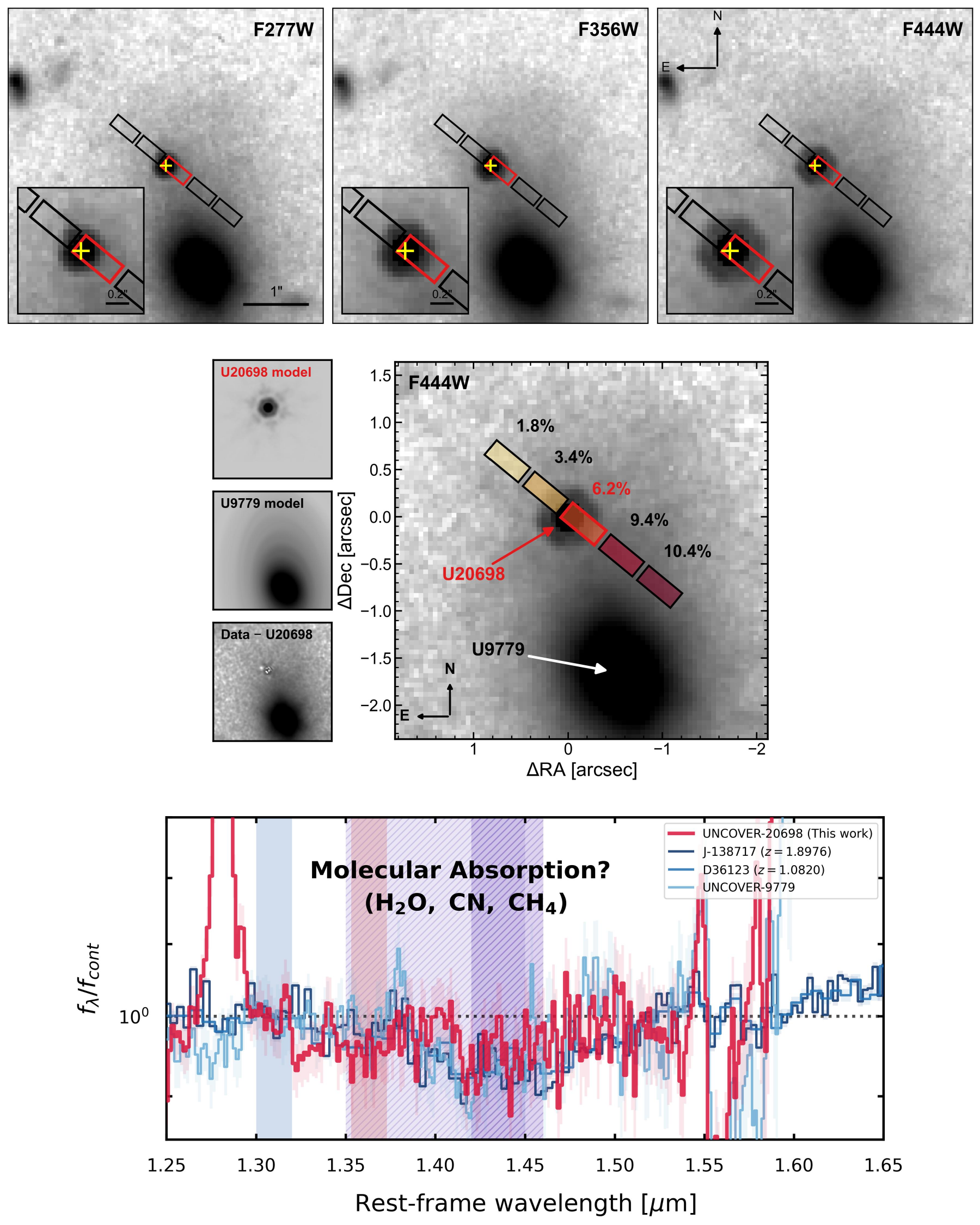}
    \caption{\textbf{Top:} NIRCam F277W, F356W, and F444W cutouts ($5^{\prime\prime} \times 5^{\prime\prime}$) with the NIRSpec/MSA shutter positions sampled by the three nods overlaid. The red shutter is the one covering \lrdname, whose centroid is marked by the yellow cross in the insets. The LRD lies close to the corner of the shutter. \textbf{Middle:} F444W image with the same shutters, color-coded by the light of U9779 falling within each of them, expressed as a percentage of the light of \lrdname in its own shutter. The small panels on the left show the models of \lrdname and U9779, and the image after subtracting \lrdname. \textbf{Bottom:} continuum-normalized PRISM spectrum of \lrdname (red) compared with those of U9779 and of two quiescent galaxies at Cosmic Noon (blue), around the rest-frame $1.4\,\mu$m feature. Shaded regions mark the wavelength ranges where molecular absorption is expected, and the two windows adopted for $r_{\rm H_2O}$.}
\label{fig:possible_explanations}
\end{figure}

\noindent {\bf Scenario 1: systematics in the data reduction and in-shutter source position.} At the redshift of U20698, the two windows used to compute $r_{\rm H_2O}$ fall at $\approx4.44$--$4.69\,\mu$m, toward the red end of the NIRSpec/PRISM coverage. Although the SNR is still high at these wavelengths ($\approx25$--30 per pixel), $r_{\rm H_2O}$ changes from $-0.19$ in the DJA spectrum to $-0.15$ and $-0.16$ in our nodding and master-background reductions of the same exposures. As shown in the zoom-in panel of Figure~\ref{fig:water_phoenix}, the three reductions agree in the blue window but diverge by $\approx5$--$10\%$ at rest-frame $\approx1.37$--$1.44\,\mu$m, meaning that the way the data are handled alone can alter the continuum where the index is measured. More importantly, all three spectra bend down at the red end more than the photometry allows. When normalized at F430M, they reproduce the measured F410M and F444W fluxes within $\approx3\%$, but they fall $10$--$14\%$ below F460M and $15$--$22\%$ below F480M. Since the red window of the index lies within F460M, this bending alone depresses it by $\approx8$--$11\%$ relative to the blue one, an effect comparable to the signal we are trying to measure. A plausible origin is the position of U20698 in its shutter. The source lies close to a corner (Figure~\ref{fig:possible_explanations}, top panel), only $\approx0.05^{\prime\prime}$ from its edges, while the PSF has a FWHM of $\approx0.15^{\prime\prime}$ at these wavelengths. The light lost at the shutter edges, and the corrections needed to recover it, therefore grow toward the red end of the spectrum, where any residual error can bend the continuum precisely between the two windows.

\noindent {\bf Scenario 2: contamination from the quiescent companion.} U20698 lies within the extended stellar halo of the massive quiescent galaxy U9779 ($\approx15\,\rm pkpc$; Figure~\ref{fig:rgb_spec}), which is at the same redshift ($z=2.4115\pm0.0030$) and displays a broad dip at rest-frame $\approx1.42$--$1.46\,\mu$m with a depth comparable to that seen in U20698 (Figure~\ref{fig:possible_explanations}, bottom panel). Modeling U9779 in the F444W image, we find that its light contributes $\approx6\%$ of the flux of U20698 in its own shutter, and up to $\approx10\%$ in the shutters closer to U9779 sampled during the nodding (Figure~\ref{fig:possible_explanations}, middle panel). Interestingly, this is of the same order as the fraction of the flux attributed to the cool component in the two-component fits ($7$--$9\%$). Although such a contamination is unlikely to be the sole origin of the feature, it can contribute to it.

\noindent {\bf Scenario 3: a real feature, but not unique to LRDs.} Even assuming that the depression in U20698 is real (i.e., not due to systematics in the data reduction nor to contamination from nearby sources), its presence alone cannot be regarded as a “smoking gun” for a cool envelope surrounding the black hole, as expected in the BH* scenario. Indeed, a broad, shallow depression at $\approx1.3$--$1.5\,\mu$m is a well-known signature of evolved stellar populations, arising from H$_2$O and CN bands in the atmospheres of cool giants. It is observed in the nuclei of nearby galaxies (\citealt{mason_2015, riffel_2015}) and in the PRISM spectra of quiescent galaxies at Cosmic Noon, with a depth comparable to that of U20698 ($\approx6$--$7\%$ below the continuum). For instance, D36123 at $z=1.082$ (\citealt{lu_2024}), J-138717 at $z=1.88$ (\citealt{bevacqua+25}), and the companion U9779 (see Figure~\ref{fig:possible_explanations}, bottom panel for a comparison). Moreover, Liu et al. in prep. find that this feature is common among X-ray-selected AGN at $0.3<z<2.3$, with a strength that increases with the age of the stellar population and that ordinary stellar population models can reproduce. A stellar contribution to the feature in U20698 therefore cannot be excluded, provided that starlight, either from its own host galaxy or from the halo of U9779, supplies a significant fraction of the continuum at these wavelengths.

\section{Subtraction of neighboring sources}\label{app:modeling}
\lrdname lies only \SI{1.75}{\arcsec} away from U9779, so it is immersed in the extended light of this passive galaxy. Moreover, it has a blue companion at about \SI{0.2}{\arcsec}, clearly visible in the HST/ACS and NIRCam short-wavelength cutouts in Figure~\ref{fig:rgb_spec} (see also Figure 1 of \citealt{baggen_26}). \citet{wang_abs_2026} already pointed out that this companion is detected in the NIRCam grism data from the ALT survey (\citealt{naidu_all_2024}) thanks to its He\,{\sc i} emission, meaning that it lies at the same redshift as \lrdname. In any case, both sources must be removed before measuring the photometry of our target.

In each HST and NIRCam band, we modeled the three sources together. We described UNCOVER-A2744-9779 with elliptical isophotes, as implemented in \texttt{photutils} (\citealt{bradley_2025}), i.e., without assuming any surface brightness profile. \lrdname and its blue companion were instead treated as point sources, adopting PSF models from \texttt{STPSF} (\citealt{perrin_stpsf}) for NIRCam, matched to the mosaics by means of field stars, and empirical PSFs for HST. The two steps were iterated until convergence. The flux of the blue companion was left free at $\lambda_{\rm obs} < 2.3\,\mu$m, where it is well detected, and constrained to follow its power-law SED at longer wavelengths, where we expect it could contribute only $\approx 1\%$ of the flux of \lrdname.

For MIRI, we followed the same approach. We first modeled U9779 in F560W, where it is brightest, and then used that model as a template for the remaining bands, convolved to the corresponding PSF and with a free normalization. At these wavelengths the blue companion is negligible ($<1\%$).

\begin{figure}
    \centering
    \includegraphics[width=\linewidth]{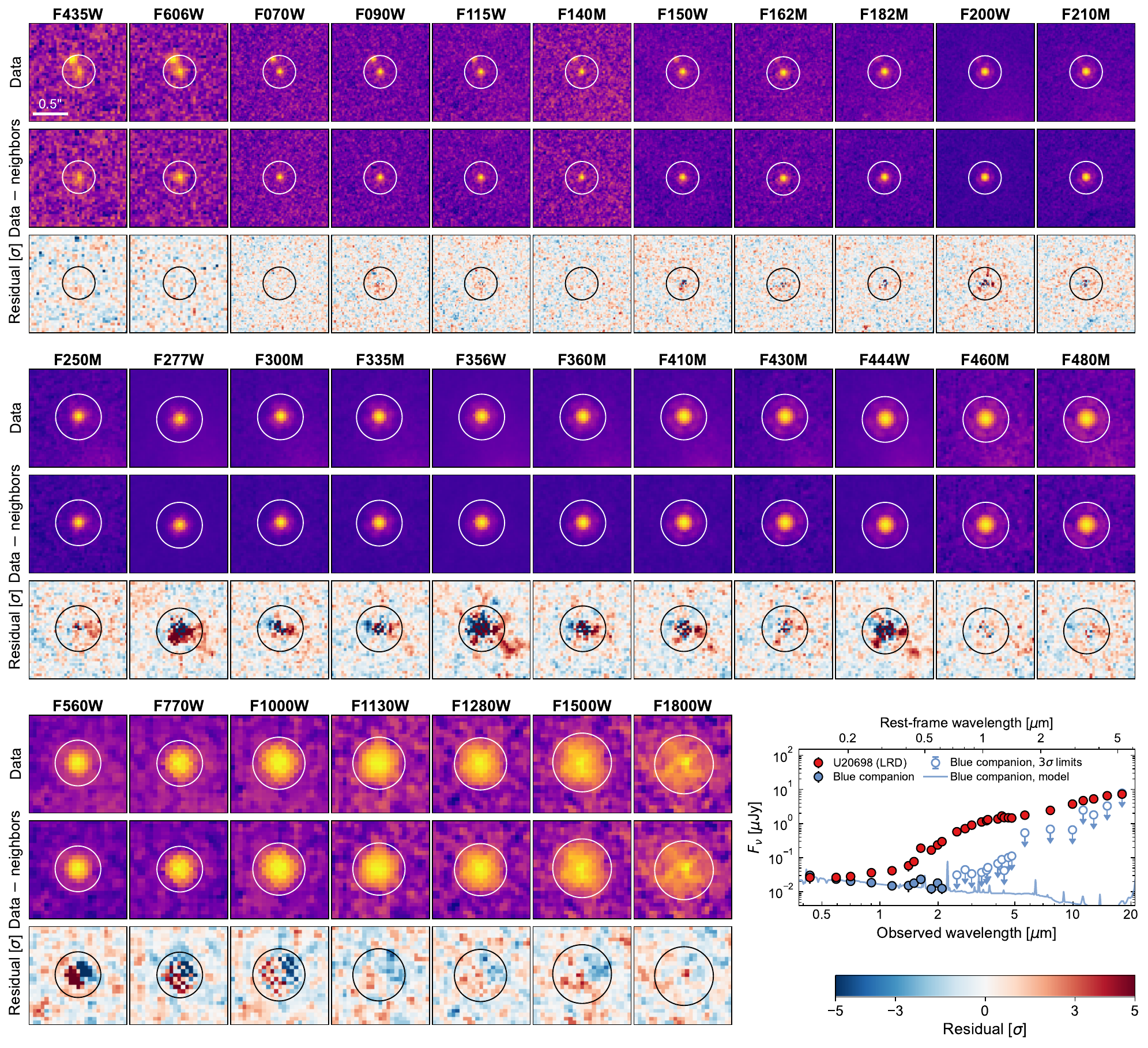}
    \caption{Subtraction of the neighboring sources around \lrdname in all the HST, NIRCam, and MIRI bands used in this work. For each band, we show the original image (top), the image after subtracting U9779 and the blue companion (U20698-b; middle), and the residuals after removing \lrdname as well, in units of the pixel noise $\sigma$ (bottom). All cutouts are $1.5^{\prime\prime} \times 1.5^{\prime\prime}$, with north up and east to the left. Circles mark the apertures adopted for the photometry. The bottom-right panel shows the resulting photometry of \lrdname (red circles) and of its blue companion (blue squares). The solid blue line represents the best-fit SED obtained from CIGALE \citep{boquien_cigale_2019}. The blue companion exhibits negligible dust attenuation ($E(B-V) = 0.01$) and it is characterized by a low stellar mass ($\log_{10}(M_\bigstar/M_\odot)=7.14\pm0.19$) and star formation rate ($\mathrm{SFR})$ of $0.39 \pm 0.02\,M_\odot\,\mathrm{yr}^{-1}$.}
    \label{fig:modeling}
\end{figure}

Figure~\ref{fig:modeling} shows the images before and after the subtraction, together with the residuals once \lrdname is removed as well. The light of U9779 falling within the photometric aperture of \lrdname amounts to $\approx 10\%$ of its flux in the NIRCam long-wavelength bands and in F560W, and drops to $\approx 2$--$3\%$ at $\lambda_{\rm obs} \gtrsim 11\,\mu$m. The bottom-right panel of the same figure shows the resulting photometry of \lrdname and of its blue companion. The latter has a blue and nearly flat SED, and it is as bright as \lrdname only in the rest-frame UV.

To verify that this procedure does not bias the photometry of \lrdname, we measured the light of U9779 in an identical aperture placed at the diametrically opposite position with respect to its center, where no model is needed. The two estimates agree to within $\approx 1$--$3\%$ of the flux of \lrdname at $\lambda_{\rm obs} > 2\,\mu$m, well below the $5\%$ uncertainty floor adopted in our analysis.

\section{Alternative tests of the infrared excess}\label{app:dust_tests}

\begin{figure*}
\centering
\includegraphics[width=\textwidth]{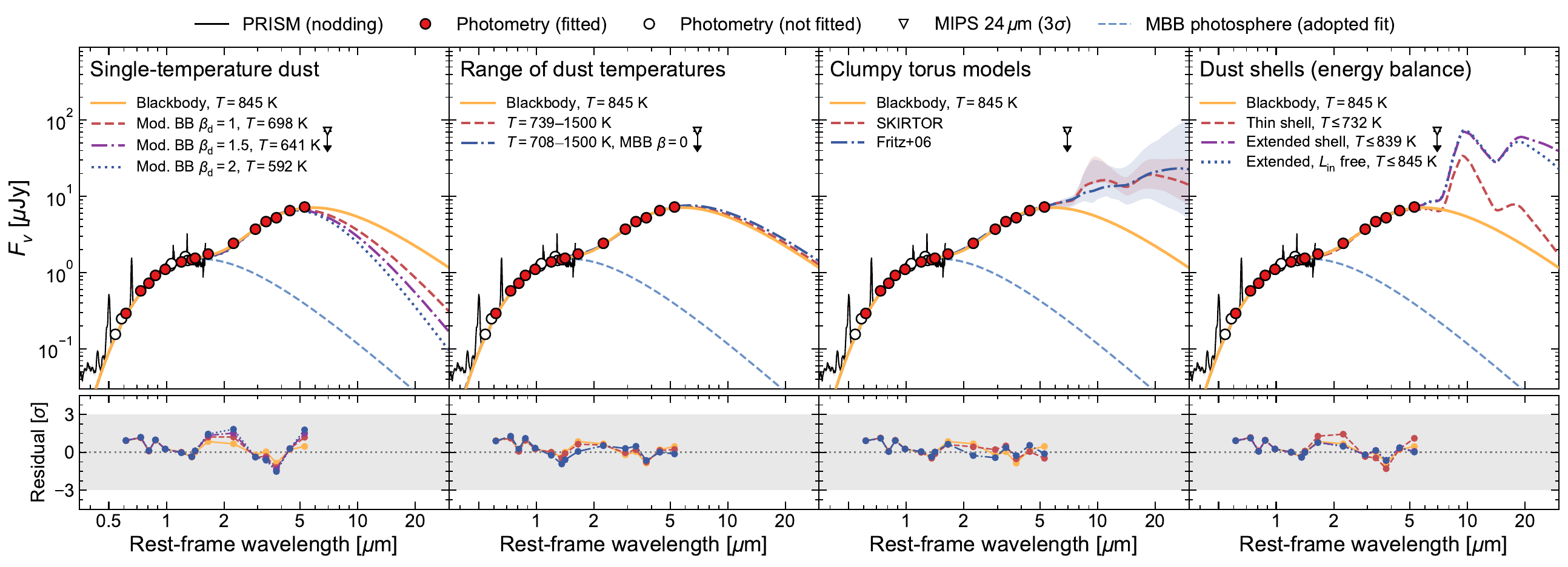}
\caption{Alternative descriptions of the infrared excess of U20698, fitted to the same data as in Figure~\ref{fig:fit_bh*}, with the MBB always free. From left to right: single-temperature dust (BB and optically thin modified blackbodies with $\beta_{\rm d}=1$, 1.5, and 2); dust with a power-law distribution of temperatures up to sublimation (1500\,K), also with the photosphere forced to a pure blackbody ($\beta=0$); the clumpy torus models of SKIRTOR and \citet{fritz_revisiting_2006}, with the range of acceptable solutions shaded; and dust shells heated by a central source, with temperatures set by energy balance and the light escaping the shells included. The BB fit adopted in the main text is shown in orange in all panels, and its MBB as a dashed line. All models fit the data equally well ($\chi^2_\nu\approx1.0$, compared to $\chi^2_\nu\approx5.2$ for the MBB alone) and differ only at $\lambda_{\rm rest}\gtrsim6\,\mu$m, beyond our coverage. Bottom panels show the residuals, $(\mathrm{data}-\mathrm{model})/\sigma$, for the photometry; the gray band marks $\pm3\sigma$.}
\label{fig:dust_tests}
\end{figure*}

In Section~\ref{subsect:miri_excess} we described the infrared excess with a single BB. Since this is the simplest possible choice, we tested whether the need for an additional component, and its luminosity, depend on it. So, we repeated the fit with four classes of models. In all cases the MBB is left free, so that the photosphere can adjust to the dust component. Dust luminosities are integrated over $0.05$--$1000\,\mu$m in the rest frame and compared to that of the MBB. The results are shown in Figure~\ref{fig:dust_tests}.

\textbf{Single-temperature dust.} We first replaced the BB with optically thin modified blackbodies, $F_\nu\propto\nu^{\beta_{\rm d}}B_\nu(T)$, which describe dust with a wavelength-dependent emissivity. For $\beta_{\rm d}=1$, 1.5, and 2 we obtain $T=698$, 641, and 592\,K, with $\Delta\chi^2=3.0$, 5.5, and 8.5 relative to the BB and $L_{\rm d}/L_{\rm MBB}=1.04$, 0.98, and 0.93. When $\beta_{\rm d}$ is left free, the fit returns $\beta_{\rm d}\approx0$, i.e., the BB.

\textbf{Range of dust temperatures.} Real dust around a heating source spans a range of $T$. So, we modeled the excess as a sum of blackbodies with a power-law distribution of temperatures, ${\rm d}A/{\rm d}T\propto T^{-q}$, between a free minimum temperature and the sublimation temperature (1500\,K), with $q$ also free. This gives a minimum temperature of $\approx740$\,K, with dust hotter than 1000\,K contributing at most $10\%$ of the infrared emission. Very hot dust is therefore not required. We also tested whether hot dust could replace the $\beta$ of the MBB by forcing the photosphere to a pure blackbody ($\beta=0$). However, this worsens the fit.

\textbf{Clumpy torus models.} We then used the full SKIRTOR (\citealt{stalevski_dust_2016}) and \citet{fritz_revisiting_2006} libraries, taking only their dust emission. Both libraries fit the data as well as the BB, and show that the dust luminosity is $L_{\rm d}/L_{\rm MBB}\approx2$ for the best fits and up to $\approx3$ for most acceptable solutions. These ratios are larger than for single-temperature dust because the torus models include cooler dust emitting beyond our coverage. For SKIRTOR, which also tabulates the luminosity of the illuminating disk, the best fit implies an engine about six times more luminous than the observed optical bump.

\textbf{Dust shells.} Finally, we used a simple radiative-transfer model that links the dust emission to its heating source. The dust is distributed in 24 spherical shells between $R_{\rm min}$ and $Y R_{\rm min}$ ($Y\leq30$), with density $\rho\propto r^{-p}$ and total mass $M_{\rm d}$, around a central source with an accretion-disk spectrum ($\lambda L_\lambda\propto\lambda^{0}$ below $0.1\,\mu$m and $\propto\lambda^{-0.5}$ up to $5\,\mu$m) and luminosity $L_{\rm in}$. Each shell absorbs the radiation transmitted by the inner ones, with the absorption opacity of \citet{draine_interstellar_2003}, and its temperature is set by energy balance between absorbed and emitted power. The light escaping the shells is added to the model, and the rest-frame ultraviolet bands are treated as upper limits; infrared self-absorption is neglected. We considered a thin shell and an extended distribution, with $L_{\rm in}$ either fixed or free. The fit seems reasonable only by optically thick configurations, which absorb $\gtrsim95\%$ of the central radiation, with $L_{\rm in}\approx(1.3$--$3.2)\times10^{44}$\,erg\,s$^{-1}$ (i.e., $2\text{--}5$ times $L_{\rm MBB}$), inner radii of $\approx0.5$--1\,pc, and dust temperatures $\lesssim1000$\,K. 

These very simple tests lead to the same conclusions. Indeed, the IR excess requires an additional component regardless of how it is described, and it cannot be absorbed by a different shape of the photosphere. Also, this component is hot dust at $T\approx600$--850\,K. Finally, its luminosity is comparable to that of the MBB for single-temperature dust and $2\text{--}5$ times larger when cooler dust is included. So, $L_{\rm d}\gtrsim L_{\rm MBB}$ can be considered as a lower limit. In terms of mass, the hot component corresponds to only $\approx1~M_\odot$ of dust ($0.4$--$4.5~M_\odot$, depending on the adopted opacity), while up to $\approx100~M_\odot$ of cooler dust ($T\gtrsim300$~K) emitting beyond our coverage would still be allowed by the data. Moreover, both the torus and the shell models require a heating source several times more luminous than the observed optical continuum. It is important to note that the pseudo-photosphere cannot provide this energy. Dust heated by it can re-radiate at most the fraction of its light it intercepts, and doing so with $L_{\rm d}\gtrsim L_{\rm MBB}$ would hide the photosphere itself.

\begin{figure}
\centering
\includegraphics[width=\columnwidth]{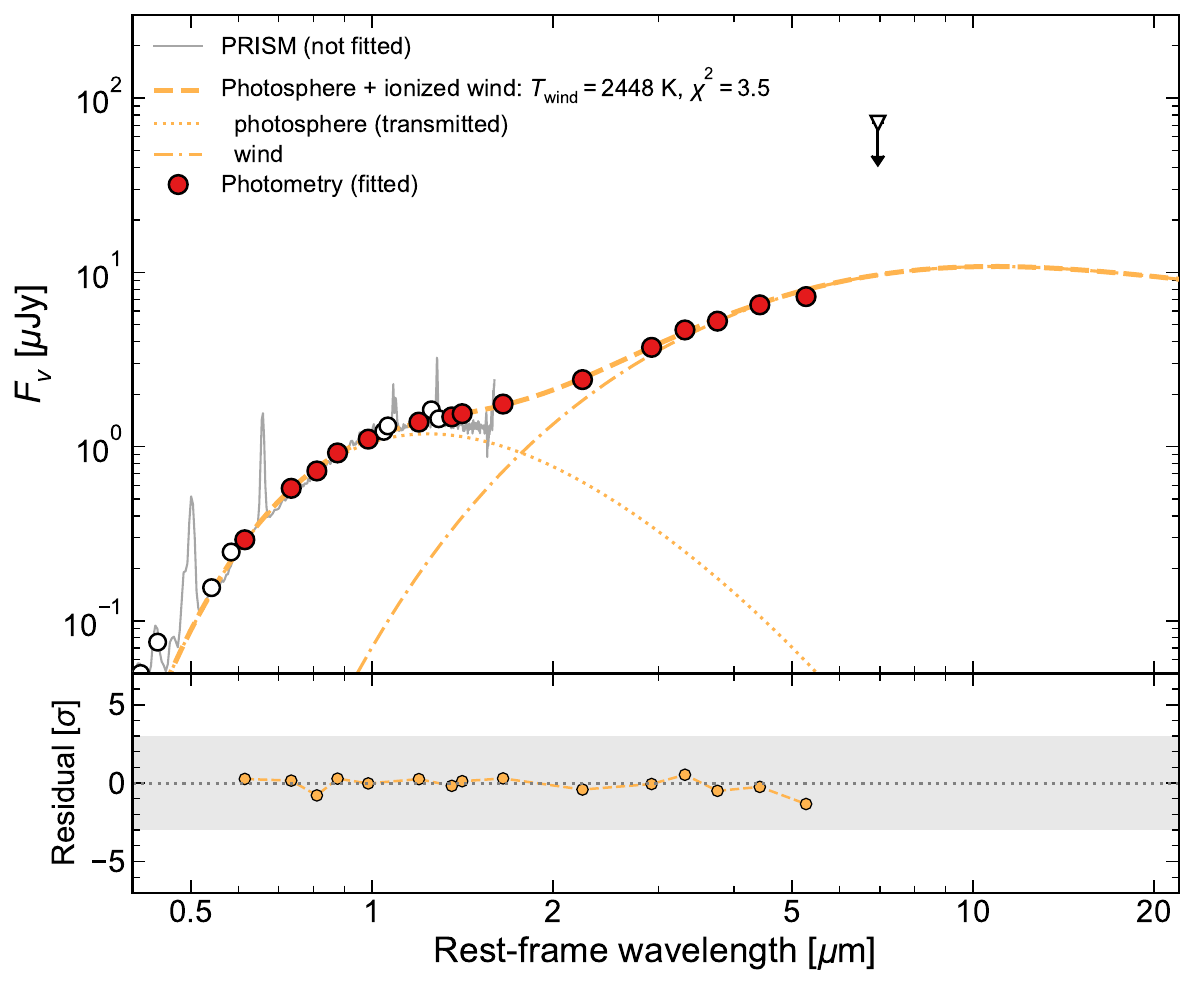}
\caption{Test on the free-free emission to fit the IR excess of U20698. The photometry is fitted with an MBB photosphere surrounded by a spherical, isothermal, fully ionized wind with an $r^{-2}$ density profile ($T_{\rm wind} = 2448$\,K, $R_0 = 0.028$\,pc). The dashed line shows the total model, the dotted line the photosphere transmitted through the wind, and the dash-dotted line the free-free emission of the wind. At this temperature hydrogen is essentially neutral, and if the gas were ionized it would overproduce Balmer and Paschen lines.}
\label{fig:freefree}
\end{figure}

\vspace{3mm}
To test whether free-free emission from ionized gas could produce the infrared excess of U20698, we replaced the hot-dust blackbody with a spherical, isothermal, fully ionized wind with density $n_e = n_0\,(R_0/r)^2$ for $r \geq R_0$, surrounding the MBB photosphere (\citealt{wright_radio_1975, panagia_spectrum_1975}). We computed the emergent free-free spectrum by integrating the radiative transfer equation along rays at each impact parameter, including free-free absorption (\citealt{panagia_spectrum_1975}), and attenuated the photosphere by the disk-averaged transmission of the wind. In Figure~\ref{fig:freefree}, we show the best-fit solution with $T_{\rm wind} = 2448$\,K, $R_0 = 0.028$\,pc, and $\dot{M} \approx 145\,(v_\infty/1000\,{\rm km\,s^{-1}})\,M_\odot\,{\rm yr^{-1}}$, which reproduces well the photometry. However, at this temperature and at the density of the wind base ($n_0 \approx 5\times10^8\,{\rm cm^{-3}}$), the Saha equation gives an ionized fraction of hydrogen of only $\approx 10^{-8}$, so the gas cannot provide the free electrons required for free-free emission. If we fix the wind temperature to $T_{\rm wind} = 10^4$\,K, as expected for photoionized gas, the spectrum becomes too flat to reproduce the rise of the excess between 2 and 5\,$\mu$m. Perhaps even more important, if the gas of our fit solution were ionized, the observed Balmer and Paschen emission lines should be at least two orders of magnitude more intense that what it is actually observed in U20698.

\bibliography{references-2}{}
\bibliographystyle{aasjournalv7}



\end{document}